\documentclass[a4paper,12pt]{article}
\usepackage{epsf, amssymb,amsmath,dsfont}
\usepackage{epsfig}
\usepackage{cite}
\usepackage{hyperref}
\usepackage{xcolor}
\usepackage{graphicx}
\usepackage{tikz}

\usetikzlibrary{decorations.pathreplacing, arrows.meta,decorations.pathmorphing}
\usetikzlibrary{arrows.meta,decorations.pathmorphing,calc}
\usepackage{bbold}
\usepackage{mathtools}
\usepackage{amsthm}

\usepackage{comment}
\usepackage[dvipsnames]{xcolor}
\usepackage{ragged2e}
\newtheorem{theorem}{Theorem}[section]

\theoremstyle{definition}
\newtheorem{definition}[theorem]{Definition}

\theoremstyle{remark}

\usetikzlibrary{arrows.meta,decorations.markings,decorations.pathmorphing}

\definecolor{bhblue}{RGB}{40,90,190}
\definecolor{bgreen}{RGB}{20,130,75}
\definecolor{leak}{RGB}{60,60,60}
\definecolor{Bbase}{RGB}{90,90,90}
\colorlet{Bfill}{Bbase!12}
\colorlet{Bline}{Bbase!80!black}
\definecolor{hpurple}{RGB}{0,128,128}

\tikzset{
  flow/.style={thick, postaction={decorate,decoration={markings,
      mark=at position 0.6 with {\arrow{Stealth[length=2.4mm]}}}}},
  orbitBH/.style={flow, bhblue},
  orbitB/.style={flow, Bline, densely dashed},
  orbitBc/.style={flow, Bline},
  orbitH/.style={flow, hpurple},
  ttl/.style={font=\bfseries, anchor=west},
}

\def\etacap{1.15}
\newcommand{\orbit}[4][]{%
  \pgfmathsetmacro{\etamax}{min(ln(#4/#3 + sqrt((#4/#3)^2+1)),\etacap)}%
  \draw[#1] plot[domain=-\etamax:\etamax, samples=50] ({#2+#3*cosh(\x)},{#3*sinh(\x)});}

\counterwithin*{equation}{section}

\hypersetup{hidelinks} % hide links in references

\makeatletter
\renewcommand\section{\@startsection {section}{1}{\z@}%
                                   {-3.5ex \@plus -1ex \@minus -.2ex}%nn
                                   {2.3ex \@plus.2ex}%
                                   {\normalfont\large\bfseries}}

\renewcommand\subsection{\@startsection{subsection}{2}{\z@}%
                                     {-3.25ex\@plus -1ex \@minus -.2ex}%
                                     {1.5ex \@plus .2ex}%
                                     {\normalfont\bfseries}}

\makeatother

\newcommand{\bea}{\begin{eqnarray}}
\newcommand{\eea}{\end{eqnarray}}
\newcommand{\beq}{\begin{equation}}
\newcommand{\eeq}{\end{equation}}
\newcommand{\bem}{\begin{pmatrix}}
\newcommand{\eem}{\end{pmatrix}}
\newcommand{\bl}{\begin{align}}
\newcommand{\el}{\end{align}}
\newcommand{\bld}{\begin{aligned}}
\newcommand{\eld}{\end{aligned}}

\def\a{\alpha}

\def\d{\delta}

\def\h{\eta}

\def\k{\kappa}             % Also, \varkappa (see below)

\def\r{\rho}                                     %     \varrho
\def\s{\sigma}                                   %     \varsigma

\def\x{\xi}

\def\L{\Lambda}

\def\ca{{\cal A}}
\def\cb{{\cal B}}

\def\cg{{\cal G}}
\def\ch{{\cal H}}

\def\caBH{{\cal M}}

\def\ct{{\cal T}}

\def\cx{{\cal X}}

\def\caR{\ca_R}
\def\caRH{\ca_{RH}}
\def\caB{\ca_B}
\def\caBH{\ca_{BH}}

\def\cbBH{\cb_{BH}}
\def\cbRH{\cb_{RH}}

\def\phiBH{\phi_{BH}}
\def\phiB{\phi_{B}}
\def\phiRH{\phi_{RH}}
\def\phiR{\phi_{R}}

\def\EH{E_{H}}

\DeclareMathOperator{\Tr}{Tr}

\newcommand{\II}{\text{II}}
\newcommand{\III}{\text{III}}
\newcommand{\Ind}{\text{Ind}}

\newcommand{\ket}[1]{|#1\rangle}

\newcommand{\bra}[1]{\langle #1 |}

\begin{document}

\centering 
${}$
\thispagestyle{empty}

\vskip 1.5cm {\large {\bf A Page Curve for Generalized Entropy\\[2mm] from Algebra Inclusions}}
%\footnote{} 
\vskip 1cm    { Jingxin Tu$^1$},  { Pim van den Heuvel$^1$}, { Jeremy van der Heijden$^{2}$}, { Erik Verlinde$^1$}\\
{\footnotesize\vskip 0.5cm  \textit{$^1$Institute for Theoretical Physics, University of Amsterdam\\
Science Park 904,
1090 GL Amsterdam,  
The Netherlands\\
\vskip 0.5cm $^2$Department of Physics and Astronomy, University of British Columbia\\ 6224 Agricultural Road, Vancouver B.C. V6T 1Z1, Canada\\}}
{\vskip 0.5cm \texttt{\href{mailto:j.tu2@uva.nl}{j.tu2@uva.nl}, \href{mailto: p.vandenheuvel@uva.nl}{p.vandenheuvel@uva.nl}, \href{mailto: jeremy.vanderheijden@ubc.ca}{jeremy.vanderheijden@ubc.ca}, \href{mailto: e.p.verlinde@uva.nl}{e.p.verlinde@uva.nl}}}

\vspace{1cm}

\begin{abstract}
\baselineskip=16pt

We introduce an entropic quantity for a general finite-index inclusion of von Neumann algebras, which exhibits the analogue of a Page transition. We derive conditions on the states that saturate the bounds on this entropic quantity, and determine whether the upward or downward slope of the Page curve is realized. Motivated by the Hawking process for black holes, we show that these conditions are related by an entanglement swap, corresponding to the transition between states before and after the decoding described in \cite{Corbeel:2026xqb}. We evaluate the entropic quantity for an inclusion of modular crossed product algebras, and show that it reduces to a difference of renormalized entanglement entropies. For a certain class of states, this expression admits a semiclassical interpretation in terms of the black hole generalized entropy, and reproduces the qualitative behavior of the Page curve. In particular, the entropy difference formally decomposes into a state-independent change of the area term, arising from a rescaling of the trace, and a state-dependent contribution corresponding to the change in QFT entropy. Finally, we derive an explicit formula for the canonical endomorphism associated with the crossed product inclusion and discuss its role in the Page transition.

\end{abstract}
\raggedright
\justifying

\newpage

\setcounter{page}{1}
\tableofcontents

\newpage

\section{Introduction}

A necessary diagnostic of the unitarity of black hole evaporation is that the entanglement entropy of the radiation follows the Page curve \cite{Page:1993df, Page:1993wv,almheiri2019entropy, penington2020entanglement}. The quantum extremal surface (QES) prescription \cite{lewkowycz2013generalised, faulkner2013quantum, dong2016deriving, dong2018entropy}, coming from our improved understanding of the AdS/CFT correspondence, has marked a significant step toward reconciling the unitary microscopic evolution with its effective spacetime description. This framework not only reproduces the Page curve from a semiclassical perspective but also offers new insight into the interior structure of black holes. In particular, it reveals the existence of an ``island region” that, after the Page time, becomes part of the entanglement wedge of the radiation. The existence of this island, signaling the non-empty extremal surface, leads to the decrease of the generalized entropy associated to the black hole after the Page time and provides a check for the unitarity of the black hole evaporation.

Arguably, a complete microscopic understanding of the QES prescription and the island region is still lacking. In finite-dimensional models, the transmission of information, and the associated Page curve, results from the change of the entanglement structure between the black hole interior and the radiation degrees of freedom. However, the quantum mechanical systems associated to bulk QFTs in a (semiclassical) spacetime region, which appear in the discussion of the QES prescription, are infinite-dimensional. This mismatch makes it difficult to precisely describe the emergence of the island region in the black hole interior and establish how the mechanism for information transfer is related to the QES prescription. 

Recent developments in operator algebras in gravitational systems (see e.g., \cite{witten2022gravity,leutheusser2021emergent,leutheusser2022subalgebra,Leutheusser:2021qhd, DeBoer:2019kdj,
Furuya:2023fei, Ouseph:2023juq, deBoer:2025rxx, AliAhmad:2024saq, AliAhmad:2025oli, Klinger:2026kqj}) have shed some light on this discussion. It has been argued that, in the AdS/CFT setting, the infinite-dimensional type $\III_1$ von Neumann algebras that appear in bulk quantum field theory \cite{leutheusser2021emergent,leutheusser2022subalgebra} arise as dual operator algebras in the strict large $N$ limit of the boundary CFT. In the regime of semiclassical gravity, gravitational dressing further deforms the type $\III_1$ algebra into a type $\II_{\infty}$ algebra through the so-called crossed product construction \cite{witten2022gravity}. This gives the algebra a notion of renormalized entanglement entropy, which agrees with the generalized entropy up to a state-independent constant in certain settings \cite{Chandrasekaran:2022eqq,Chandrasekaran:2022cip}. The gravitational interpretation of subfactors and index of von Neumann algebras was also explored in \cite{Palumbo:2026eyg,Leutheusser:2025zvp}.

In \cite{ Corbeel:2026xqb}, following earlier work \cite{vanderHeijden:2024tdk}, a superset of the authors presented an infinite-dimensional version of the Yoshida-Kitaev protocol adapted to general von Neumann algebras. The aim was to model a discrete evaporation step that extracts a finite amount of information from the black hole subsystem, and to understand the algebraic conditions for information loss/recovery. The goal of the present paper is to precisely measure the amount of information that is released in one time step and to define the analogue of the Page curve in this infinite-dimensional algebraic setting.

The main ingredient required for this is to have a well-defined notion of entanglement entropy. This poses an immediate challenge for type $\III$ von Neumann algebras, since the naive von Neumann entropy diverges. To this end, we will introduce an entropic quantity $\Delta S$ associated to a finite-index inclusion of von Neumann algebras that plays a role analogous to a difference of entanglement entropies. 
Physical considerations suggest that $\Delta S$ should satisfy certain bounds. The entropy difference due to the emission of the radiation is determined by the first law of thermodynamics:
\beq
\Delta S = \beta \Delta E~,
\eeq
where $\Delta E$ is the amount of energy emitted in the radiation process and $\beta$ denotes the inverse Hawking temperature of the black hole. In the usual description of the Hawking process, the change in the black hole entropy, as measured by its horizon area, will be negative, while the change in the coarse-grained \emph{thermodynamic} entropy of the radiation will be positive. The microscopic \emph{entanglement} entropy of the black hole, on the other hand, should be equal to that of the radiation and will increase or decrease depending on whether we consider the situation before or after the Page time. 

In general, the change in the entanglement entropy will be bounded by the maximal decrease in the black hole entropy and the maximal increase of the coarse-grained entropy of the radiation. Given a finite amount of emitted radiation, the maximal increase of the von Neumann entropy occurs when the radiation is maximally entangled with the remaining black hole, while the maximal decrease happens when the emitted late radiation is maximally entangled with the early radiation. In the microscopic theory, in which both the radiation and black hole systems are represented by finite-dimensional Hilbert spaces, the maximal change in entropy $\Delta S_{\rm max}$ is related to the dimension $d_H$ of the Hilbert space associated with the emitted radiation via
\beq
 \Delta S_{\rm max} = \log d_H~.
\eeq
The change in the microscopic von Neumann entropy will be bounded from below and above by the maximum decrease or increase: 
\beq \label{eq:inequalitiesS}
-  \log d_H \, \leq \,  \Delta S \, \leq  \, \log d_H~.
\eeq
The conditions to saturate the maximum decrease or increase, corresponding to the downward or upward slopes in the Page curve, are exactly those required for information recovery or loss introduced in \cite{Corbeel:2026xqb}. In infinite dimensions, there is generally no Hilbert space factorization but the role of $d_H$ will be played by the square root of the Jones--Kosaki index, through the relation
\beq 
\Ind\, E = d_H^2~,
\eeq
where $E$ is a suitable conditional expectation that relates the algebra before to the algebra after the finite evaporation step.

To motivate our formula for $\Delta S$ and its connection to the generalized entropy, we consider the {\it modular crossed product} construction. This construction extends a type III$_1$ von Neumann algebra $\mathcal{A}$ to a type II$_\infty$ algebra $\widehat{\mathcal{A}}$ by introducing an additional generator $\hat h$ that implements modular flow on suitably dressed versions of the operators. The resulting algebra admits a semifinite trace, which allows for the definition of a renormalized entropy. We show that, for an appropriate choice of trace normalization, $\Delta S$ reduces to the difference of renormalized entropies before and after the evaporation step. Importantly, the definition of $\Delta S$ itself does not rely on the existence of such a trace, which can instead be viewed as a choice of regulator \cite{kudlerflam2023covariant}. Furthermore, the renormalized entropy admits a formal decomposition into an area contribution and a matter QFT entropy, establishing a connection with the generalized entropy. This allows us to give an interpretation of the Page transition for $\Delta S$ in terms of a semiclassical Page curve for generalized entropy.

An important subtlety is that the modular crossed product algebras associated with an inclusion of type III$_1$ von Neumann algebras do not necessarily form an inclusion themselves. To compare their renormalized entropies, we therefore construct an appropriate embedding map, expressed in terms of the Connes cocycle, which explicitly realizes the encoding and decoding conditions within the crossed product framework. We then compute the canonical endomorphism associated with the resulting inclusion. As discussed in \cite{Corbeel:2026xqb}, this endomorphism identifies operators in the black hole interior with operators in the radiation through an algebraic analogue of a quantum teleportation protocol. We show that the canonical endomorphism for the modular crossed product inclusion decomposes into two contributions: one acting on the underlying type III$_1$ algebra $\mathcal{A}$ and another accounting for the reduction in renormalized entropy. In fact, its action on the modular generator $\hat h \in \widehat{\mathcal{A}}$ fixes the relative normalization of the subalgebra traces.

\paragraph{Outline:}
The organization of the paper is as follows. In section~\ref{sec:Algebraic Setting}, we will review the operator algebraic model developed in \cite{Corbeel:2026xqb}, and announce the main results of the present paper, including a formula for $\Delta S$. In section~\ref{sec:pagecurve}, we will motivate this formula by writing it as a difference of renormalized entropies in the case that the algebras exhibit a (semifinite) trace. We then derive the algebraic conditions for the upward and downward slope of the associated Page curve. In section~\ref{sec:generalized entropy}, we specialize to the case where our algebra is type $\III_1$, and carry out the crossed product construction explicitly. This motivates the heuristic interpretation of our entropic quantity in terms of a change in generalized entropy, and thus leads to the equivalent of the Page curve in a semiclassical context. In addition, we show which part of the entropy change is due to a change in the ``area term'', and which part is due to a change in the matter entropy. Finally, we derive the canonical endomorphism for an inclusion of crossed product algebras and explain its role in the evaporation step. Some technical results on von Neumann algebras can be found in appendix \ref{app:A}.

\section{An algebraic model for black hole evaporation}
\label{sec:Algebraic Setting}

In this section, we will review the algebraic version of the Yoshida--Kitaev protocol introduced in \cite{Corbeel:2026xqb}, as well as summarize our results. We will present the relevant algebras for the black hole and radiation degrees of freedom in section \ref{subsec:bh algebra}, and introduce the notion of conditional expectation and Jones--Kosaki index as a way of measuring the amount of information, in section \ref{subsec:conditional expectation}. In addition, results obtained in sections \ref{sec:pagecurve} and \ref{sec:generalized entropy} will be announced in subsections \ref{subsec:entropicdifference} and \ref{subsec:intrgenentrop}, respectively.

\subsection{The black hole and radiation subsystems}
\label{subsec:bh algebra}

We would like to divide our system into degrees of freedom associated to the black hole and the Hawking radiation. For infinite-dimensional systems, we cannot generally subdivide our system in terms of the Hilbert space structure of the theory. Instead, we divide our system according to a choice of subalgebra of operators acting on the global Hilbert space $\mathcal{H}$. 

We denote the subalgebra of operators that act on the black hole degrees of freedom by ${\cal A}_{BH}\subset B(\mathcal{H})$. We denote by ${\cal A}_R$ the operator algebra associated with those radiation degrees of freedom that have permanently left the black hole\footnote{For example, by putting it in a non-gravitational bath so that it describes a region that is no longer in causal contact with the black hole.}, and that act as a purifier for the black hole subsystem. We can then identify ${\cal A}_R$ with the commutant algebra 
\beq 
\mathcal{A}_{R}=\{ a'\in \mathcal{B}(\mathcal{H})\, |\, [a',a]=0~, \, \forall a\in \mathcal{A}_{BH} \}~.
\eeq
We will assume that the above algebras are von Neumann algebra factors, which means that $\mathcal{A}_{BH}\cap \mathcal{A}_R =\mathbb{C}1$.

The global state of the system is denoted by $|\Phi\rangle \in \mathcal{H}$, and we will assume that it is sufficiently {\it entangled} so that we can develop the relevant tools from the modular theory. To be precise, the state $|\Phi\rangle$ is a cyclic and separating state for the algebra $\mathcal{A}_{BH}$. By the cyclicity of $|\Phi\rangle$, all vectors in the global Hilbert space can be approximated by acting with operators in $\mathcal{A}_{BH}$ on $|\Phi\rangle$, i.e. $\ca_{BH}\ket{\Phi}$ is dense in $\ch$. The separating condition ensures that one cannot annihilate $|\Phi\rangle$ with any non-zero operator in the algebra.

We now assume that the black hole has released a finite amount of information, leading to a subalgebra with fewer degrees of freedom ${\cal A}_B\subset {\cal A}_{BH}$. While the algebra associated to the black hole system gets smaller during the evaporation step, the radiation algebra grows. The discrete evaporation step is thus modeled by the following change of algebras:
\beq
{\cal A}_{BH} \rightarrow {\cal A}_B~,\qquad  \qquad {\cal A}_R \rightarrow {\cal A}_{RH}~.
\label{eq:inclusions}
\eeq

By taking expectation values with respect to the state $|\Phi\rangle $, we can define the following linear functionals on the algebras:
\beq
\phi_{BH}(a)=\langle \Phi| a|\Phi\rangle~,\qquad \qquad \phi_{B}(b)=\langle \Phi| b|\Phi\rangle~,
\label{eq:weights_on_Ab_Abh}
\eeq
for $a\in {\cal A}_{BH}$ and $b\in {\cal A}_{B}$. One can think of these as representing the information in a black hole state before and after the evaporation step. Similarly, we define linear functionals associated to the radiation algebras:
\beq
\phi_{RH}(b')=\langle \Phi| b'|\Phi\rangle~, \qquad \qquad \phi_{R}(a')=\langle \Phi| a'|\Phi\rangle~,
\eeq
for $b'\in {\cal A}_{RH}$ and $a'\in {\cal A}_{R}$, which have an analogous interpretation.\footnote{We would like to stress that some statements we make in the rest of this paper also hold when the corresponding linear functionals are \emph{weights}, and not states. States are normalized weights such that $\phi(1)=1$. In this sense weights are a generalization of states in that they are allowed to take on the value infinity on a subset of the operators (for a precise definition we refer to appendix \ref{app:weights}). For simplicity, we restrict our attention to states, unless otherwise specified.}

\subsection{A measure of information transfer}
\label{subsec:conditional expectation}

To identify the information that is transferred from the black hole to the radiation subsystem, we associate conditional expectations to the algebra inclusions
\beq 
E_I: {\cal A}_{BH}\to {\cal A}_B~, \qquad  \qquad  E_H': {\cal A}_{RH} \to {\cal A}_R~.
\eeq
In the finite-dimensional example, these would correspond to taking a (normalized) partial trace over the interior subsystem before the evaporation step, whose Hilbert space has the same dimension as the emitted Hawking radiation after the evaporation step, i.e.,
\beq \label{eq:partialtrace}
E_I(a) = \frac{1}{d_H}\Tr_{H}(a)~, \quad a \in \caBH~.
\eeq
The infinite-dimensional generalization involves a unital map $E_I$ that leaves the subalgebra invariant, i.e., $E_I(b)=b$ for $b\in \mathcal{A}_B$, and satisfies some additional properties, like the bimodule property (see appendix \ref{sec:appendixB}).

Since we are interested in extracting a finite amount of information from the black hole, we assume that the conditional expectation $E_I$ has a finite index $\Ind E_I$, which provides a measure for the relative size of the subalgebra ${\cal A}_B$ with respect to ${\cal A}_{BH}$ (see appendix \ref{sec:appendixB} for more details). When we think of the conditional expectation in terms of a partial trace, cf. \eqref{eq:partialtrace}, the index can be thought of as the square of the dimension of the Hilbert space associated to the emitted Hawking radiation. More generally, it is given in terms of the quantum (or statistical) dimension $d_H \in [1,\infty]$ via the relation 
\beq
\Ind E_I \ \equiv \  d_H^2~.
\label{eq:index-quantumdim}
\eeq
We would like to stress that not all von Neumann algebra inclusions allow for conditional expectations with finite index. As we will see, this is quite a restrictive assumption, and for now we simply motivate it in our toy model by the fact that we would like to extract a finite amount of information from the black hole. In the discussion section, we will comment on which statements remain valid for infinite index inclusions. 

\subsection{An entropic quantity before and after the Page time}
\label{subsec:entropicdifference}
An important observation is that the states $\phi_B$ and $\phi_R$ on the subalgebras ${\cal A}_B$ and ${\cal A}_R$ respectively can be extended to the full algebras ${\cal A}_{BH}$ and ${\cal A}_{RH}$ by using the conditional expectations $E_{I}$ and $E'_H$. From the properties of the maps $E_I$ and $E'_H$, it is easy to verify that $\phi_B\circ E_I$ and $\phi_R\circ E'_H$ define states on the algebras ${\cal A}_{BH}$ and ${\cal A}_{RH}$ respectively. As we introduced before, the states $\phiBH$ and $\phiRH$ are defined on the algebras $\caBH$ and $\caRH$ respectively. One way to compare them is to consider the relative entropy of $\phi_{BH}$ and $\phi_{RH}$ with the corresponding states $\phi_B\circ E_I$ and $\phi_R\circ E'_H$, which is defined in terms of the corresponding relative modular operators. To this end, we introduce the following entropic quantity:\footnote{A related quantity was introduced in \cite{Sahu:2025upe,Sahu:2026xyt,Sahu:2026rwk} to study the algebraic origin of generalized entanglement wedges.}
\beq
\boxed{\;\Delta S \equiv \log d_H - S_{\rm rel}(\phi_{RH}\,\| \,\phi_R\circ E'_H) = -\log d_H +S_{\rm rel} (\phi_{BH}\,\|\,\phi_B\circ E_I)~,\;} \label{eq:entropydifference}
\eeq
where we have included a term $\log d_H$ for reasons that will become clear later, and $S_{\rm rel}$ is given by Araki's definition of the relative entropy \cite{araki1977relative}. The fact that the left and right hand sides of the above equation are equal is known as the \emph{entropy certainty relation} and, as we will explain further below, is an immediate consequence of the definition of the index, as developed by Kosaki \cite{kosaki1998type}. 

We would like to argue that the quantity defined in \eqref{eq:entropydifference} provides a means to measure the change of information contained in the black hole subsystem or, equivalently, the radiation subsystem, before and after the evaporation step. This motivates the choice of notation $\Delta S$. By positivity of relative entropy it follows that \eqref{eq:entropydifference} is bounded by 
\beq 
-\log d_H \leq \Delta S\leq \log d_H~,
\eeq
the bounds being saturated precisely when:
\beq 
\Delta S = \begin{cases}
    +\log d_H \qquad \mbox{for} \qquad \phi_{RH}=\phi_R\circ E'_H~, \\
    -\log d_H \qquad \mbox{for} \qquad \phi_{BH}=\phi_B\circ E_I~.
\end{cases} \label{eq:saturation}
\eeq

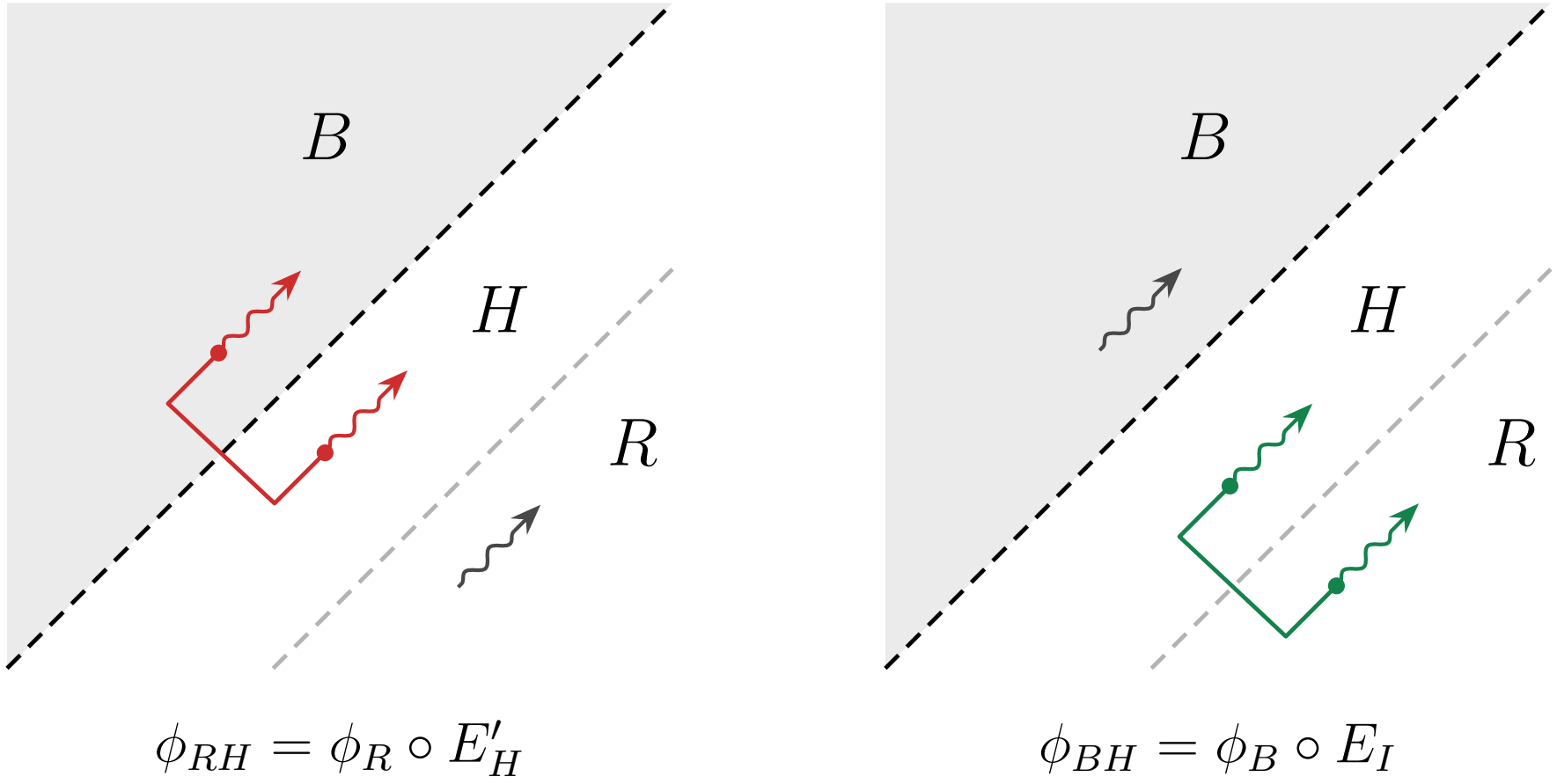
\begin{figure}
    \centering
\begin{tikzpicture}[line width=0.6pt, >=Stealth]
  % colours shared with the other figures
  \definecolor{abcol}{RGB}{235,235,235}   % interior B (light grey)
  \definecolor{psiH}{RGB}{205,45,45}      % pair across the horizon (red)
  \definecolor{psiI}{RGB}{20,130,75}      % pair across the H|R split (green)
  \definecolor{quant}{RGB}{72,72,72}      % unpaired quanta (dark grey)
  \tikzset{
    quantum/.style={->, line width=0.8pt, decorate,
      decoration={snake, amplitude=1.3pt, segment length=2.6mm, pre length=1pt, post length=1.6mm}},
    pair/.style={line width=0.9pt, line join=round},
    horizon/.style={dash pattern=on 4pt off 2.5pt, line width=0.9pt},
    split/.style={dash pattern=on 4pt off 2.5pt, gray!60, line width=0.9pt},
    lab/.style={font=\large},
  }
  % Positions are set in light-cone coordinates s = x+y (along the horizon) and
  % u = y-x (across it): the horizon is u = 0, the H|R split is u = -2.
  \newcommand{\lc}[3]{\coordinate (#1) at ({((#2)-(#3))/2},{((#2)+(#3))/2});}  % \lc{name}{s}{u}
  % one panel: background, horizon, H|R split and labels
  \newcommand{\panelbg}{%
    \fill[abcol] (0,0) -- (0,5) -- (5,5) -- cycle;
    \draw[split] (2,0) -- (5,3);
    \draw[horizon] (0,0) -- (5,5);
    \lc{LB}{6.4}{1.6}  \node[lab] at (LB) {$B$};
    \lc{LH}{6.4}{-1.0} \node[lab] at (LH) {$H$};
    \lc{LR}{6.4}{-3.0} \node[lab] at (LR) {$R$};}
  % entangled pair straddling the line u = #2 (colour #1)
  \newcommand{\epair}[2]{%
    \lc{v}{3.2}{#2+0.78}
    \coordinate (d1) at ($(v)+(0.38,0.38)$);
    \coordinate (c2) at ($(v)+(0.8,-0.75)$);
    \coordinate (d2) at ($(c2)+(0.38,0.38)$);
    \draw[pair, #1] (d1) -- (v) -- (c2) -- (d2);
    \draw[quantum, #1] (d1) -- ++(0.62,0.62);
    \draw[quantum, #1] (d2) -- ++(0.62,0.62);
    \fill[#1] (d1) circle (1.8pt);
    \fill[#1] (d2) circle (1.8pt);}
  % unpaired quantum at distance 0.78 on the far side of the line u = #1
  \newcommand{\lone}[1]{\lc{q}{4.0}{#1}\draw[quantum, quant] (q) -- ++(0.62,0.62);}

  % ------------------------------ left panel ------------------------------
  \panelbg
  \epair{psiH}{0}          % pair across the horizon (B and H)
  \lone{-2.78}             % earlier radiation in R
  \node at (2.5,-0.6) {$\phi_{RH}=\phi_R\circ E'_H$};

  % ------------------------------ right panel -----------------------------
  \begin{scope}[xshift=6.6cm]
    \panelbg
    \epair{psiI}{-2}       % pair across the H|R split (H and R)
    \lone{0.78}            % quantum inside B
    \node at (2.5,-0.6) {$\phi_{BH}=\phi_B\circ E_I$};
  \end{scope}
\end{tikzpicture}

    \caption{A pictorial representation of the entanglement structure in the global state $\ket{\Phi}$ when the bounds on $\Delta S$ are saturated. Left: the condition $\phi_{RH}=\phi_R\circ E'_H$ corresponds to an increase $\Delta S = +\log d_H$ if we restrict from the subsystem $BH$ to $B$. Right: the condition $\phi_{BH}=\phi_B\circ E_I$ leads to a decrease $\Delta S = -\log d_H$ if we restrict from the subsystem $BH$ to $B$.}
    \label{fig:conditions}
\end{figure}

Physically, we would like to interpret both saturating cases in the following way. Recall that in the finite-dimensional example, cf. \eqref{eq:partialtrace}, the first condition \beq
\phiRH = \phiR \circ \EH'~,
\eeq
translates to the statement that the state $\phiRH$ acts like a partial trace over the subsystem corresponding to the newly emitted Hawking radiation in $H$. This in turn means that the associated density matrix for this part of the system is maximally mixed, and therefore the newly emitted Hawking radiation in the subsystem $H$ is maximally entangled with the black hole degrees of freedom in $B$. Therefore, the condition $\phiRH = \phiR \circ \EH'$ signals maximal entanglement between the black hole and Hawking radiation subsystems, and thus an increase in entanglement after emission of said radiation. By similar reasoning, the second condition 
\beq 
\phiBH=\phiB\circ E_I~,
\eeq
suggests that the late Hawking radiation in $H$ is maximally entangled with the early radiation in $R$.\footnote{In the case that $\mathcal{A}_{BH}=\mathcal{A}_B\otimes M_{d_H}(\mathbb{C})$ and $E_I$ is given by \eqref{eq:partialtrace}, the density matrix $\rho_{\phiB \circ E_I}$ is $\rho_{\phi_B}\otimes\mathbb{1}/d_H$, so that the emitted system $H$ is maximally mixed and uncorrelated with the remaining black hole.} Therefore, if this condition is satisfied, the entanglement between the subsystems $B$ and $RH$ after the evaporation step is smaller than the one between $BH$ and $R$ before the evaporation step. The quantity $\Delta S$ defined in \eqref{eq:entropydifference} provides a quantitative measure for this change in entanglement through \eqref{eq:saturation}. We will make this statement more precise in section \ref{sec:pagecurve}, by relating it to a difference of renormalized von Neumann entropies.

The above discussion is closely related to the firewall paradox, in the sense that the former situation, where the newly emitted Hawking radiation is entangled with the black hole, is necessary to ensure a smooth horizon, while the latter condition, where the newly emitted Hawking radiation is entangled with the old Hawking radiation, is necessary to ensure that the outside Hawking radiation gets purified. It breaks the entanglement pattern across the horizon, so this situation is usually associated with a firewall. As explained in the previous paper \cite{Corbeel:2026xqb}, this tension is addressed by taking into account a notion of \emph{computational complexity} associated to the decoding, so that an observer with insufficient computational capability falls through a smooth horizon.

\subsection{Relation to the generalized entropy}
\label{subsec:intrgenentrop}
We stress that the formula \eqref{eq:entropydifference} is well defined for all von Neumann algebra types, provided we have a conditional expectation of finite index. To interpret the quantity $\Delta S$ as an actual entropy difference, we assume in section \ref{sec:pagecurve} that we have a semifinite trace on the algebra, and use it to define a notion of renormalized entropy. In the case that we are dealing with type $\III$ algebras such a trace does not exist, but in section \ref{sec:generalized entropy} we argue that the modular crossed product can be used as a regulating procedure to introduce a semifinite trace with respect to which one can define a renormalized entropy. 

To make a connection with the generalized entropy, we will compute the renormalized entropy for a special class of states, so that \eqref{eq:entropydifference} evaluates to a difference of generalized entropies before and after the evaporation step. In particular, based on a formal\footnote{The decomposition into geometric quantities relies on a formal splitting of the modular operator, which, strictly speaking, is not valid for type III algebras.}  split of the generalized entropy we can give a physical interpretation to the different terms in \eqref{eq:entropydifference}:
\beq
\boxed{\;\Delta S_{\mathrm{gen}}=\underbrace{-\log d_H}_{\text{area}}\ +\ \underbrace{S_{\mathrm{rel}}\big(\phiBH\,\big\|\,\phiB\circ E_I\big)}_{\text{QFT}}~,}
\eeq
where the first term can be traced back to the black hole losing some degrees of freedom, and the trace having to rescale to accommodate that, and the second term is related to the change in QFT entropy, which is always non-negative. As discussed, depending on whether the pre-Page time conditions, or the post-Page time conditions are satisfied, the second term either overcompensates for the loss of entropy in the first term, leading to an upward curve, or is zero, leading to a downward curve. We will comment on this further in section \ref{sec:generalized entropy}.

\section{Page curve for renormalized entropies}
\label{sec:pagecurve}

Let us now investigate when \eqref{eq:entropydifference} can be expressed as an entropy difference. In section \ref{subsec:renormalized vN entropy}, we introduce a notion of renormalized von Neumann entropy for the case where the algebra has an associated (semifinite) trace. In section \ref{subsec:algebra page curve}, we will rewrite \eqref{eq:entropydifference} as a difference of such renormalized entropies, corresponding to the situation before and after the evaporation step. We will also explain in section \ref{subsec:encoding} how the conditions that lead to the Page curve relate to the discussion on information encoding/decoding in \cite{Corbeel:2026xqb}.

\subsection{A notion of renormalized entropy}
\label{subsec:renormalized vN entropy}

While in infinite dimensions the usual formula for von Neumann entropy does not generally apply, we can still define a related entropic quantity provided that we have a trace $\tau$ on the algebra. Let us define
\begin{equation} 
    S_\tau(\phi) \equiv  -\tau\left(\rho_{\phi}\log\rho_{\phi}\right)~, \qquad \rho_\phi \equiv\frac{d\phi}{d\tau}~,
    \label{eq:renorment}
\end{equation}
where $\rho_{\phi}$ is the associated ``density matrix'' with the property that $\tau(\rho_{\phi} a) = \phi(a)$. Note that we have expressed $\rho_{\phi}$ in terms of $\phi$ and $\tau$ via a derivative notation that originates in Connes' spatial theory \cite{CONNES1980153}. We use this notation primarily to make manifest certain properties that we will use later, for example, the following inversion and chain rule for weights $\phi$ and $\chi$:
\beq
\left(\frac{d\phi}{d\tau}\right)^{-1}=\frac{d\tau}{d\phi}~, \qquad
\left(\frac{d\tau}{d\phi}\right)\left(\frac{d\phi}{d\chi}\right)=\left(\frac{d\tau}{d\chi}\right)~.
\eeq
We refer to appendix \ref{app:A} for more details on this notation and other relevant properties that will be used below. It is not difficult to see that one can re-express the above formula in terms of a relative entropy as \cite{longo2022note}
\beq \label{eq:ren_ent}
S_{\tau}(\phi)=- S_{\text{rel}}(\phi\|\tau)~.
\eeq
In this sense,  \eqref{eq:renorment} defines a notion of \textit{renormalized entropy} (also called Segal entropy \cite{ohya2004quantum}) with respect to the reference weight $\tau$. 

To further motivate this terminology, we consider the case of a state $\phi$ on a finite algebra $M_d(\mathbb{C})$, in which case there is a canonical tracial state $\tau$ normalized such that $\tau(\mathds{1})=1$, namely $\tau = \frac{1}{d}\Tr$ where $\Tr$ is the usual matrix trace. We can rescale $\rho_{\phi}= \widetilde{\rho_\phi} d$ where $\widetilde{\rho_\phi}$ is the usual density matrix of the state $\phi$ with respect to the trace $\Tr$. We then have
\beq \label{eq:finite_entropy}
S_\tau(\phi) = S_{\rm vN}(\phi) - \log d~, \qquad S_{\rm vN}(\phi)\equiv - \Tr (\widetilde{\rho_\phi} \log \widetilde{\rho_\phi})~,
\eeq
so it corresponds to the usual von Neumann entropy of the state $\phi$ with a shift of $\log d$, the entropy of the maximally mixed state, subtracted. It is then not surprising that the renormalized entropy is non-positive, as it defines an entropy difference with the state of maximal entropy. Equation \eqref{eq:renorment} provides a generalization of this to the infinite-dimensional setting, with respect to the formally infinite entropy of the tracial weight.

\subsection{Algebraic conditions for the Page curve}
\label{subsec:algebra page curve}
As the notation suggests, the renormalized entropy depends on which trace $\tau$ one uses to define it. For type II$_{\infty}$ factors the trace is unique up to normalization and is thus subject to an arbitrary rescaling.\footnote{In the case of a type II$_1$ algebra, there is a canonical normalization which sets $\tau(\mathds{1})=1$.} Given an inclusion of algebras $\ca_{B}\subset \ca_{BH}$, we have to make a choice which tracial weights to use in comparing the renormalized entropies of the respective algebras.

Let us denote the trace on the algebra $\ca_{BH}$ by $\tau_{BH}$. The conditional expectation $E_I$ is chosen to be compatible with the trace in the sense that
\begin{equation} \label{eq:trace_invariance}
    \tau_{BH} = \tau_{BH}|_{\caB}\circ E_I~.
\end{equation}
Assuming that the conditional expectation has finite index \eqref{eq:index-quantumdim}, we can normalize the trace $\tau_B$ on the subalgebra $\ca_B$ such that 
\beq  \label{eq:relative_normalization}
\tau_{B} \equiv \frac{1}{d_H}\tau_{BH}|_{\caB}~.
\eeq
Using the invariance under conditional expectations and a version of the chain rule for spatial derivatives, the operator $\rho_{\phi_{BH}}^{it}$ used to define $S_{\tau_{BH}}(\phiBH)$ can be rewritten according to

\begin{equation}
\begin{aligned}
    \frac{d\tau_{BH}}{d\phiBH} = \frac{d(\tau_{BH}|_{\caB} \circ E_I)}{d(\phiB\circ E_I)}\frac{d(\phiB\circ E_I)}{d\phiBH} &= \frac{d\tau_{BH}|_{\caB}}{d\phiB}\frac{d(\phiB\circ E_I)}{d\phiBH}\\
    &=d_H\frac{d\tau_{B}}{d\phiB}\frac{d(\phiB\circ E_I)}{d\phiBH}~.
    \label{eq:rewritespatder}
\end{aligned}
\end{equation}

Taking the logarithm\footnote{To be precise, one should write out the operator $\rho_{\phi_{BH}}^{it}$, and then differentiate with respect to $t$, take $t=0$, and then take the logarithm to avoid issues of non-commuting cocycles when taking the logarithm.} and the expectation value on both sides of \eqref{eq:rewritespatder}, we obtain
\beq 
\phi_{BH}\left( \log \frac{d\tau_{BH}}{d\phiBH}\right) = \phi_{B}\left( \log \frac{d\tau_{B}}{d\phiB}\right)+ \phi_{BH}\left( \log \frac{d(\phiB\circ E_I)}{d\phiBH}\right) +\log d_H~,
\eeq
and using the definition of the renormalized entropy and Araki's relative entropy, it follows that 
\begin{equation}
\boxed{
 S_{\tau_B}(\phiB) - S_{\tau_{BH}}(\phiBH) = S_{\text{rel}}(\phiBH \|\phiB \circ E_I)-\log d_H~.}
    \label{eq:renormentdifvsrelent}
\end{equation}
This shows that $\Delta S$ is a difference of renormalized entropies. 

We can equivalently write the above expression from the perspective of the radiation degrees of freedom. The relation between the conditional expectations $E_I$ and $E'_H$ on black hole and radiation subalgebras is characterized by Kosaki's relation \cite{Kosaki1986Extension}:
\begin{equation}
    \frac{d(\phiB\circ E_I)}{d\phiR}\frac{d(\phiR\circ \EH')}{d\phiB} = \frac{1}{\Ind E_I}~,
    \label{eq:kosakirelation}
\end{equation}
or its entropic incarnation, the so-called \textit{entropy certainty relation} \cite{Xu2020,Casini:2019kex, Magan:2020ake,Hollands:2020owv}. It is obtained by taking the logarithm\footnote{The two spatial derivative operators in the Kosaki relation commute, as they are each other's inverses up to a rescaling, by the Kosaki relation.} of \eqref{eq:kosakirelation} and the expectation value with respect to $\ket{\Phi}$, to obtain
\begin{equation}
S_{\text{rel}}(\phiBH\|\phi_B\circ E_I) + S_{\text{rel}}(\phiRH\|\phi_R\circ E'_H) = \log\Ind E_I~.
\label{eq:entropycertainty}
\end{equation}
Using~\eqref{eq:index-quantumdim} to evenly distribute normalization factors on both sides, we arrive at
\begin{equation}
    \begin{aligned}
         S_{\text{rel}}(\phiBH\|\phi_B\circ E_I) - \log d_H &= \log d_H -S_{\text{rel}}(\phiRH\|\phi_R\circ E'_H)~,
    \end{aligned}
\end{equation}
at which point we obtain the following equivalent expressions for the entropy difference:
\begin{equation}
\Delta S\equiv  S_{\text{rel}}(\phiBH\|\phi_B\circ E_I) - \log d_H = \log d_H -S_{\text{rel}}(\phiRH\|\phi_R\circ E'_H)~.
\label{eq:entropydiff}
\end{equation}
The right-hand side can be expressed in terms of the entropy difference on the radiation algebras. Denoting the trace on the algebra $\mathcal{A}_{RH}$ by $\tau_{RH}$ and its rescaled version on $\mathcal{A}_R$ by $\tau_R=\frac{1}{d_H}\tau_{RH}|_{\caR}$, we can thus write 
\beq 
 S_{\tau_{RH}}(\phiRH) - S_{\tau_{R}}(\phiR) = \log d_H-S_{\text{rel}}(\phiRH \|\phiR \circ E_H')~.
\eeq

The above computation explains the interpretation of the entropic quantity $\Delta S$ in terms of a difference of entropies associated to an algebra inclusion. However, equation \eqref{eq:entropydifference} does not explicitly involve the choice of trace, so the quantity is well-defined for any finite-index inclusion of von Neumann algebras. Even in the case of type $\III_1$ von Neumann algebras, however, one can write the result as a renormalized entropy difference by using the modular crossed product construction, as will be shown in section \ref{sec:generalized entropy}. 

Now that we have identified  $\Delta S$ with an entropy difference, we can discuss its interpretation in terms of the Page curve, namely by determining the conditions that have to be satisfied for the entropy $S_{\tau}(\phi)$ to increase or decrease when restricting to the relevant subalgebra. For example, if the newly emitted radiation is entangled with the remaining black hole, i.e. $\phiRH=\phiR\circ E'_H$,
we have 
\beq 
S_{\tau_{RH}}(\phiRH) - S_{\tau_{R}}(\phiR)  = \log d_H~,
\eeq
so the renormalized entropy increases by $\log d_H$ when we enlarge the radiation algebra $\mathcal{A}_R\to \mathcal{A}_{RH}$. We interpret this as a pre-Page time condition. Similarly, when the new radiation is entangled with the early radiation, i.e. $\phi_{BH}=\phi
_B \circ E_I$, the entropy difference is negative when we enlarge $\mathcal{A}_R\to \mathcal{A}_{RH}$, which causes the downward slope that is required after the Page time. The two limiting cases are therefore given by
\begin{equation}
\begin{aligned}
    \Delta S = 
    \begin{cases}
        +\log d_H~, \qquad &\text{for} \qquad \phiRH = \phiR \circ \EH'~,\\
        -\log d_H~, \qquad &\text{for} \qquad \phiBH=\phiB\circ E_I~.
    \end{cases}
    \label{eq:conditionspagecurve}
\end{aligned}
\end{equation}

As a further motivation for introducing \eqref{eq:entropydiff}, we can evaluate the formula for an inclusion of finite-dimensional algebras $\mathcal{A}_B=M_{d_B}(\mathbb{C})\subset \mathcal{A}_{BH}=M_{d_{BH}}(\mathbb{C})$. In that case, the renormalized entropy has an explicit expression in terms of the von Neumann entropy minus the entropy of the maximally entangled state, cf. \eqref{eq:finite_entropy}. We thus obtain
\begin{equation}
    \begin{aligned}
        \Delta S 
        &= S_{\rm vN}(\phiB) - \log d_{B} - S_{\rm vN}(\phiBH) + \log d_{BH} - \log d_H\\
        &=S_{\rm vN}(\phiB) - S_{\rm vN}(\phiBH)~,
    \end{aligned}
\end{equation}
where we use that $d_{BH}=d_Bd_H$. This shows that $\Delta S$ is a difference of microscopic von Neumann entropies that appear in the usual discussion of the Page curve for finite-dimensional subsystems. 

\subsection{Relation to encoding and decoding conditions}
\label{subsec:encoding}
We would like to elaborate briefly on how the current work is related to \cite{Corbeel:2026xqb}. In particular, the conditions
\beq
\phiBH=\phiB\circ E_I~, \quad \text{and} \quad \phiRH=\phiR\circ E'_H~,
\label{eq:conditionsrestated}
\eeq
have a natural interpretation in the information recovery protocol developed there. To this end, we introduce the following states 
\beq
\ket
{\Psi_I} = V_I\ket{\Phi}, \quad \text{and} \quad \ket{\Psi_H}=V_H\ket{\Phi}~,
\label{eq:decodstates}
\eeq
associated to isometries $V_I, V_H$ respectively. These define the \emph{Jones projectors} 
\beq 
e_I\equiv V_IV_I^\dagger~, \qquad e_H\equiv V_H V_H^\dagger~,
\eeq
associated to the conditional expectations $E_I$ and $E_H'$. One important property of the states \eqref{eq:decodstates} is that they are invariant under application of the relevant Jones projector, e.g., $e_I\ket{\Psi_I} = \ket{\Psi_I}$. These states can then be used to define states on the extended algebras 
\begin{equation}
    \cbBH \equiv \langle\caBH, e_I\rangle~,\qquad \cbRH\equiv \langle \caRH,e_H\rangle~,
\end{equation}
defined through Jones' basic construction \cite{jones1983index}. Actually, we can go further and make even larger algebras $\langle \cb_{BH},e_H\rangle$, which gives rise to a series of inclusions known as the \textit{Jones tower}:
\begin{equation}
    \ca_B \subset \ca_{BH} \subset \cb_{BH} \subset \langle\cb_{BH},e_H\rangle~.
\end{equation}

\begin{figure}
    \centering 
    \resizebox{0.65\linewidth}{!}{%
\begin{tikzpicture}[line width=0.5pt, font=\footnotesize]
  % --- parameters -----------------------------------------------------------
  \def\H{4.2}       % height of the diagram
  \def\h{2.1}     % half height (\H/2)
  \def\xB{2.1}    % tip (QES) of A_B
  \def\xBH{3.1}   % tip of A_BH (dotted)
  \def\xBRH{\xBH}   % tip of B_RH (dotted)
  \def\xBBH{4.1}  % tip (QES) of B_BH
  \pgfmathsetmacro{\W}{\xBBH+\h}   % width: B_R wedge ends in the corners
  \def\nwig{48}    % number of wiggles in each singularity
  % colours matched to the modular-flow figure
  \definecolor{abcol}{RGB}{235,235,235}   % A_B fill (light grey)
  \definecolor{abtxt}{RGB}{72,72,72}      % A_B in the title (dark grey)
  \definecolor{bbhcol}{RGB}{240,243,250}  % B_BH fill (light blue)
  \definecolor{bbhtxt}{RGB}{40,90,190}    % B_BH in the title (blue)
  \definecolor{dotPsiI}{RGB}{20,130,75}   % |Psi_I> (green)
  \definecolor{dotPsiH}{RGB}{205,45,45}   % |Psi_H> (red)
  \definecolor{gamtxt}{RGB}{20,20,110}    % gamma^{-1} in the title
  \pgfmathsetmacro{\seg}{\W/\nwig}
  \tikzset{singdec/.style={decoration={snake, amplitude=0.7pt, segment length=\seg cm}}}

  % --- regions, clipped to the wiggly singularities -------------------------
  \begin{scope}
    \clip (0,0) decorate[singdec]{-- (\W,0)} -- (\W,\H)
                decorate[singdec]{-- (0,\H)} -- cycle;
    \fill[bbhcol] (0,-0.1) -- (0,\H+0.1) -- (\xBBH-\h-0.1,\H+0.1) -- (\xBBH,\h)
                  -- (\xBBH-\h-0.1,-0.1) -- cycle;
    \fill[abcol]  (0,-0.1) -- (0,\H+0.1) -- (\xB-\h-0.1,\H+0.1) -- (\xB,\h)
                  -- (\xB-\h-0.1,-0.1) -- cycle;
  \end{scope}

  % --- wedge boundaries -----------------------------------------------------
  \draw (\xB-\h,\H) -- (\xB+\h,0)      (\xB-\h,0) -- (\xB+\h,\H);
  \draw (\xBBH-\h,\H) -- (\xBBH+\h,0)  (\xBBH-\h,0) -- (\xBBH+\h,\H);
  \draw[dotted, line width=0.7pt] (\xBH-\h,\H) -- (\xBH,\h) -- (\xBH-\h,0);
  \draw[dotted, line width=0.7pt] (\xBRH+\h,\H) -- (\xBRH,\h) -- (\xBRH+\h,0);

  % --- boundaries and singularities -----------------------------------------
  \draw (0,0) -- (0,\H)  (\W,0) -- (\W,\H);
  \draw[decorate, singdec] (0,0) -- (\W,0);
  \draw[decorate, singdec] (\W,\H) -- (0,\H);

  % --- labels ---------------------------------------------------------------
  \node at ({\xB/3},\h) {$\mathcal{A}_B$};                 % centroid of the wedge
  \node[rotate=-45] at (\xBBH-\h+0.22,\H-0.72) {$\mathcal{B}_{BH}$};
  % points to which the states are assigned
  \fill[dotPsiI] (\xBH,\h) circle (1.3pt);
  \fill[dotPsiH] (\xBBH,\h) circle (1.3pt);
  \node at ({(\xBBH+2*\W)/3},\h) {$\mathcal{A}_{RH}$};       % centroid of the wedge
  \node[rotate=-45] at (\xBH-\h+0.22,\H-0.72) {$\mathcal{A}_{BH}$};
  \node[rotate=45] at (\xBRH+\h-0.22,\H-0.72) {$\mathcal{B}_{RH}$};
  % entangled pairs straddling the horizons at the two crossings
  \tikzset{pair/.style={decorate, decoration={snake, amplitude=0.6pt, segment length=1.3mm,
                        pre length=1.3pt, post length=1.3pt}, line width=0.6pt}}
  \foreach \xc/\col in {\xBH/dotPsiI, \xBBH/dotPsiH}{
    \draw[pair, \col] (\xc-0.33,\h-0.25) -- (\xc+0.33,\h-0.25);
    \fill[\col] (\xc-0.33,\h-0.25) circle (1.1pt);
    \fill[\col] (\xc+0.33,\h-0.25) circle (1.1pt);
  }
  % states at the two crossings
  \node[font=\scriptsize, inner sep=0pt, color=dotPsiI] at (\xBH,\h+0.45) {$\lvert\Psi_I\rangle$};
  \node[font=\scriptsize, inner sep=0pt, color=dotPsiH] at (\xBBH,\h+0.45) {$\lvert\Psi_H\rangle$};
\end{tikzpicture}}
    \caption{A pictorial spacetime diagram associated to the algebra inclusion $\mathcal{A}_B\subset \mathcal{A}_{BH}\subset \mathcal{B}_{BH}$. The canonical shift $\gamma^{-1}$ maps the algebra $\ca_B$ (grey) to the algebra $\cb_{BH}$ (blue). In addition, we have indicated for which algebra divisions the states $\ket{\Psi_I}$ (green) and $\ket{\Psi_H}$ (red) are cyclic and separating, implying that near the indicated point the state looks like a frozen vacuum state. The geometric interpretation suggested by the diagram should not be taken too literally, since the corresponding inclusions of spacetime algebras do not admit finite-index conditional expectations.}
    \label{fig:canonicalshift}
\end{figure}
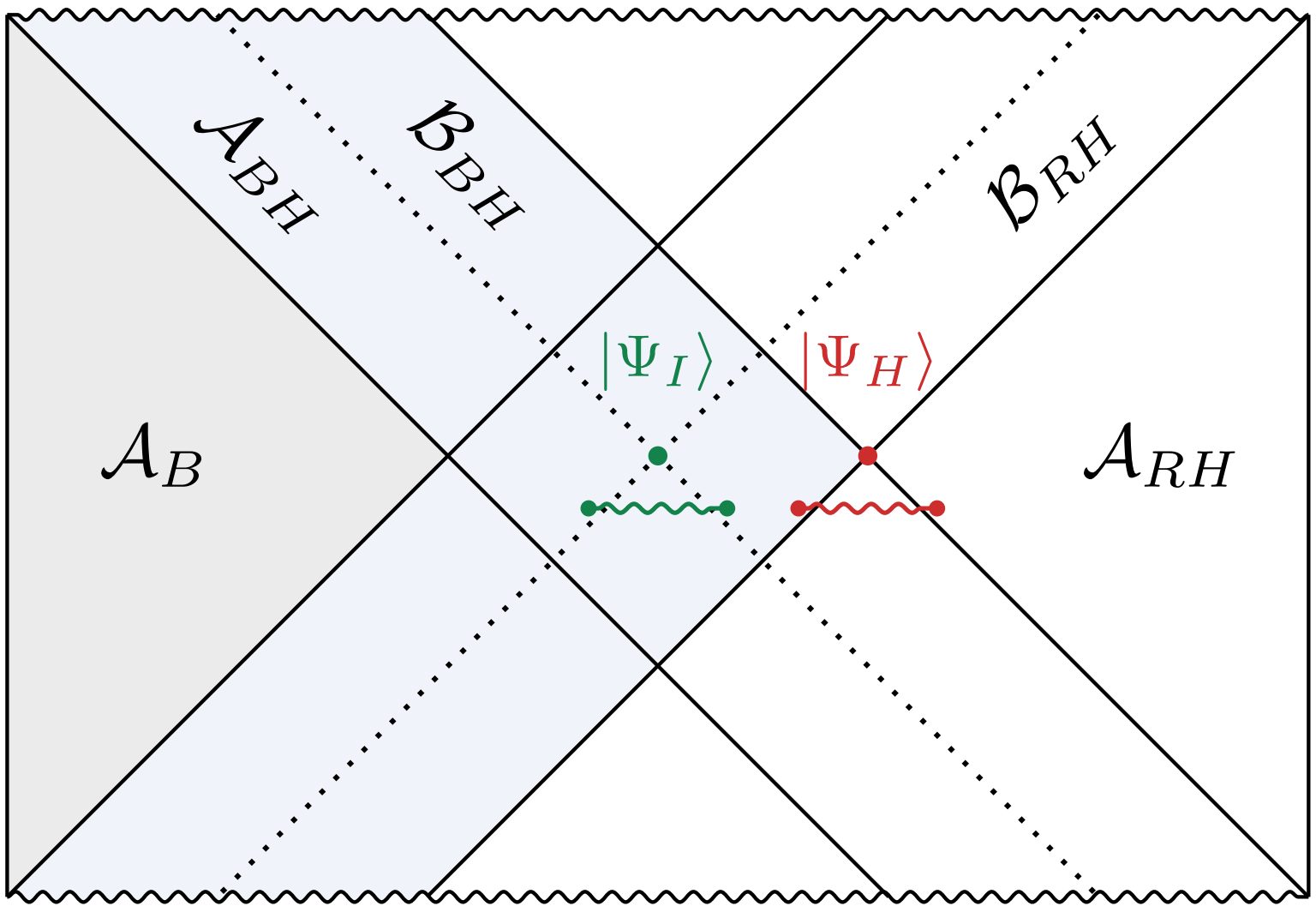

Then we can construct a map between the algebras $\cb_{BH}$ and $\ca_B$, the so-called {\em canonical endomorphism} $\gamma:\cb_{BH} \rightarrow \ca_B$,  which can be used to move by two steps up or down the Jones tower. This map is given by the formula \cite{Longo1987,longo1989index}
\begin{equation}
    \gamma (\cdot) \equiv J_{\phi_B} J_{\phi_{BH}} (\cdot) J_{\phi_{BH}} J_{\phi_B}~,
\end{equation}
where $J_{\phi_{BH}}$ and $J_{\phi_B}$ are modular conjugations associated to the algebras $\ca_{BH}$ and $\ca_B$ respectively. Equivalently, the canonical endomorphism can be defined with respect to the modular conjugations associated to any subsequent inclusion in the Jones tower. In this way, the basic construction algebra $\cbBH$ can be written in terms of the inverse canonical endomorphism, which we call the {\it canonical shift}, as
\begin{equation}
    \cb_{BH} \equiv \gamma^{-1}(\ca_B)~.
\end{equation}
A pictorial spacetime diagram of these algebras and their relation through the canonical endomorphism is shown in figure \ref{fig:canonicalshift}. 

Using the Jones theory, we can introduce conditional expectations on the extension algebras,
\begin{equation}
    E_H: \cbBH\rightarrow\caBH~, \quad \text{and} \quad E_I': \cbRH\rightarrow \caRH~,
\end{equation}
that are directly related to the conditional expectations defined above. 
In the information recovery protocol of \cite{Corbeel:2026xqb}, we start out with the state $|\Psi_H\rangle$ in which information seems to be lost to the black hole interior. For $b'\in \mathcal{A}_{RH}$, we have\footnote{Here, we make use of the following relation between the Jones projector and the conditional expectation 
\beq 
e_Hb'e_H = E_H'(b')e_H~, \quad \forall b'\in \ca_{RH}~.\nonumber
\eeq
}
\beq 
\bra{\Psi_H} b' \ket{\Psi_H} = \bra{\Psi_H}e_H b' e_H \ket{\Psi_H} = \bra{\Psi_H} E_H'(b')e_H \ket{\Psi_H} = \bra{\Psi_H} E_H'(b')  \ket{\Psi_H}~.
\eeq
If we define the state $\psi_H$ with respect to $|\Psi_H\rangle$, and acting on $\ca_{RH}$, and realize that its restriction to $\ca_R$ is equal to $\phi_R$, the above equation shows:
\beq 
\psi_H=\phi_R\circ E_H'~.
\eeq
The state before decoding therefore gives an algebraic state that satisfies the condition that holds before the Page time \eqref{eq:conditionspagecurve}, and thus leads to an increasing entropy when the algebra shifts. 

We can summarize the information recovery protocol as a transition
\beq 
|\Psi_H\rangle \longrightarrow |\Psi_I\rangle~,
\eeq
where $|\Psi_I\rangle$ is the ``decoding state'' in which interior degrees of freedom can be decoded from the radiation. It satisfies
\beq 
\bra{\Psi_I} a \ket{\Psi_I} = \bra{\Psi_I}e_I a e_I \ket{\Psi_I} = \bra{\Psi_I} E_I(a)e_I \ket{\Psi_I} = \bra{\Psi_I} E_I(a)  \ket{\Psi_I}~,
\eeq
for $a\in \mathcal{A}_{BH}$. Defining the state $\psi_I$ on the algebra $\ca_{BH}$ with respect to $|\Psi_I\rangle$, the above equation then shows that the relevant restriction $\phi_B$ to $\caB$ reproduces the condition:
\beq 
\psi_I=\phi_B\circ E_I~.
\eeq
The algebraic condition for information recovery therefore agrees with the downward slope of the Page curve derived in \eqref{eq:conditionspagecurve}. 
In summary, the protocol explained in \cite{Corbeel:2026xqb} describes a transition from a state $\ket{\Psi_H}$ in which the entropy increases, to a state $\ket{\Psi_I}$ in which the entropy decreases.

The described conditions on the state serve to characterize the relative entropy term in the entropy difference $\Delta S$ that we defined, determining whether it is positive or zero, but the origins of the term $-\log d_H$ are less clear. This term is ambiguous and depends on the rescaling of the trace as one maps from the larger to the smaller algebra. We will see in section \ref{sec:generalized entropy} how the canonical endomorphism acts between crossed product algebras, and provides a natural way to fix how the trace gets rescaled, namely by the index of the inclusion.

\section{The modular crossed product and generalized entropies}
\label{sec:generalized entropy}

Let us now be more explicit about how to interpret the entropic quantity \eqref{eq:entropydifference} when the algebra $\mathcal{A}_{BH}$ is a type III$_1$ factor. A type III algebra does not admit a trace, so neither density matrices nor renormalized von Neumann entropies can be defined intrinsically in terms of $\mathcal{A}_{BH}$. The modular crossed product can be used as a tool, by adding to the algebra $\mathcal{A}_{BH}$ a generator that implements modular flow. The resulting algebra is a type II$_\infty$ factor, which carries a trace. In section \ref{sec:pagecurve}, we argued that one can use this trace to define a notion of renormalized entropy. More importantly, it has been shown (see e.g., \cite{witten2022gravity,Chandrasekaran:2022eqq, jensen2023generalized,Kudler-Flam:2023qfl,Klinger:2026tws,AliAhmad:2023etg}) that for a certain class of states this entropy agrees with the generalized entropy in semiclassical gravity (up to a state-independent constant). This gives a physical interpretation to some of our previous results.

Firstly, in sections \ref{sec:mod_cross} and \ref{subsec:diff general entropy} we will evaluate $\Delta S$ in terms of the modular crossed product data and give a putative interpretation in terms of the generalized entropy. Secondly, we will show how the change from the upward to downward slope conditions in \eqref{eq:conditionspagecurve} can be implemented through an algebraic map called the \emph{canonical endomorphism}. The canonical endomorphism is defined on the basic construction algebra $\cb_{BH}$ of the inclusion $\ca_B\subset\ca_{BH}$, and was an essential part of the discussion in \cite{Corbeel:2026xqb,vanderHeijden:2024tdk} as a means to transfer information from the interior to the outgoing radiation. We will show that the canonical endomorphism, when acting on the crossed product algebras, decomposes into a part that acts on the type III$_1$ algebra and a part that acts on the modular generator, which explicitly brings down the renormalized entropy by the required amount. The details of this computation are presented in section \ref{subsec:canonical endo and trace rescaling}.

\subsection{Embedding crossed product algebras} 

\label{sec:mod_cross}

In the crossed product construction one extends the algebra $\mathcal{A}_{BH}$ by an operator $\hat{h}_{}$ that generates modular flow of a state $\omega_{BH}$ on the algebra. The resulting crossed product algebra is denoted by
\beq \label{eq:crossedproduct}
\widehat{\mathcal{A}}_{BH} \equiv \mathcal{A}_{BH} \rtimes_{\omega_{BH}}\mathbb{R}~.
\eeq
To describe its generators, we introduce an additional operator $\hat{t}$, which serves as a bookkeeping device and whose commutation relation with $\hat{h}_{}$ is given by
\beq \label{eq:Htcommutator}
[\hat{h}_{},\hat{t}\,]=i~.
\eeq
The crossed product algebra is generated by the operators
\beq \label{eq:dressedop}
\Delta^{-i\hat{t}}_{\omega_{BH}}\, a\, \Delta^{i\hat{t}}_{\omega_{BH}} ~, \qquad a\in \mathcal{A}_{BH}~,
\eeq
which identify $\mathcal{A}_{BH}$ with a subalgebra of $\widehat{\mathcal{A}}_{BH}$ by ``dressing'' its elements with respect to the modular flow of $\omega_{BH}$. In addition, the algebra contains the unitaries
\beq \label{eq:unitarygen}
  e^{is \hat{h}_{}}~, \qquad  s\in \mathbb{R}~,
\eeq
which implement modular evolution in terms of the operator $\hat{h}_{}$. From the commutator \eqref{eq:Htcommutator} we obtain the useful relation
\beq \label{eq:BCH}
e^{is\hat{h}_{}}\Delta_{\omega_{BH}}^{i\hat{t}}=\Delta^{-is}_{\omega_{BH}}\Delta_{\omega_{BH}}^{i\hat{t}}e^{is\hat{h}_{}}~.
\eeq 
To make clear that the action of $\hat{h}_{}$ is defined with respect to the state $\omega_{BH}$ we will often write it with a subscript, i.e., $\hat{h}_{\omega_{BH}}$. It is a known fact that if $\mathcal{A}_{BH}$ is a type III$_1$ factor, $\widehat{\mathcal{A}}_{BH}$ is a type II$_{\infty}$ factor \cite{takesaki2003theory2}. It exhibits a trace, which allows for the definition of renormalized entropies.

Given an inclusion of algebras $\mathcal{A}_{B}\subset \mathcal{A}_{BH}$, it is however not automatic that the associated crossed product algebras form an inclusion
\beq \label{eq:cross_inclusion}
\widehat{\mathcal{A}}_{B} \overset{?}{\subset} \widehat{\mathcal{A}}_{BH}~,
\eeq
and this property depends on which states are used to construct them. If we define the algebra $\widehat{\mathcal{A}}_B$ with respect to the state $\omega_B$ that is obtained by restricting the state $\omega_{BH}$ to the subalgebra $\mathcal{A}_B$, the inclusion is not immediate. The main reason is that the modular flow of the restricted state $\omega_B$ is generally not obtained by restricting the modular flow of $\omega_{BH}$ to the subalgebra. The additional generator $\hat h_{\omega_{B}}$ is therefore not immediately related to $\hat h_{\omega_{BH}}$.

The exception occurs when the state $\omega_{BH}$ is obtained as the extension of $\omega_B$ by a conditional expectation $E_I$.\footnote{More generally, we require the condition $\omega_{BH}=\omega_B\circ T_I$, where $T_I$ is an operator-valued weight.} In this case, we do have a natural inclusion of crossed product algebras:
\beq 
\ca_B\rtimes_{\omega_{B}}\mathbb{R}\subset \ca_{BH}\rtimes_{\omega_{B}\circ E_I}\mathbb{R}~.
\eeq
In general, one needs to find a suitable embedding map, expressed in terms of the Connes cocycle, to ensure the inclusion \eqref{eq:cross_inclusion}. This embedding map is closely related to the encoding/decoding conditions discussed in section \ref{sec:pagecurve}. 

Provided that we have an inclusion of crossed product algebras, as in \eqref{eq:cross_inclusion}, we can evaluate the difference of renormalized entropies of the algebra and subalgebra respectively. Before deriving the relevant inclusion and normalization condition in section \ref{subsec:canonical endo and trace rescaling}, we will first interpret our result in terms of generalized entropies.

\subsection{Difference of generalized entropies}
\label{subsec:diff general entropy}

As shown in e.g., \cite{Chandrasekaran:2022cip,Chandrasekaran:2022eqq}, the renormalized entropy, which is defined abstractly in terms of the type II$_{\infty}$ crossed product algebra, can be interpreted physically in terms of a  generalized entropy in certain settings. 

Let $|\Omega\rangle\in\mathcal{H}$ denote a vector representative of $\omega_{BH}$. We consider a specific family of states in the crossed product Hilbert space $\widehat{\mathcal{H}}$ called  \emph{classical-quantum states}. They take the form
\beq
|\widehat\Omega\rangle=|\Omega\rangle\otimes c(\mu)~, \qquad\text{with}\quad \int_{-\infty}^{\infty}d\mu\,|c(\mu)|^2=1~,
\eeq
where $c(\mu)$ is the wavefunction in the eigenbasis of the generator $\hat h$ with the property that it varies slowly with respect to $\mu$.\footnote{For a precise definition of classical-quantum states we refer to \cite{witten2022gravity}.} We denote its expectation value by $\widehat{\omega}_{BH}(\cdot)= \bra{\widehat{\Omega}}\cdot\ket{\widehat{\Omega}}$. The state $|\Omega\rangle$ defines a natural tracial weight on the algebra $\widehat{\mathcal{A}}_{BH}$, given by 
\begin{equation}
    \tau_{BH}(\cdot)\equiv \int_{-\infty}^{\infty}d\mu \,e^{-\mu}\bra{\Omega}\cdot\ket{\Omega}~.
\end{equation}
Using the definition of the density matrix, i.e. $\widehat{\omega}_{BH}(\cdot)=\tau_{BH}(\rho_{\widehat\omega_{BH}}\cdot)$, it is easy to see that $\rho_{\widehat\omega_{BH}}=|c(\hat h)|^2\,e^{\hat h}$. From equation \eqref{eq:renorment}, its renormalized entropy can be expressed as
\beq \label{eq:entropy_reference}
S_{\tau_{BH}}(\widehat \omega_{BH})=-\langle \hat{h}_{\omega_{BH}}\rangle+S(c)~,
\eeq
where
\begin{equation}
\langle\,\cdot\,\rangle\equiv\int_{-\infty}^{\infty}d\mu\,|c(\mu)|^2\,(\,\cdot\,)~, \qquad S(c)\equiv-\int_{-\infty}^{\infty}d\mu\,|c(\mu)|^2\log|c(\mu)|^2~.
\end{equation}

For a general classical-quantum state $|\widehat{\Phi}\rangle = |\Phi\rangle\otimes c(\mu)$ with $|\Phi\rangle$ different from the reference state $|\Omega\rangle$, the entropy evaluates to \cite{Chandrasekaran:2022cip,Chandrasekaran:2022eqq,Faulkner:2024gst}
\beq \label{eq:generalized_entropy}
S_{\tau_{BH}}(\widehat{\phi}_{BH})=-\langle \hat{h}_{\omega_{BH}}\rangle - S_{\mathrm{rel}}(\phi_{BH}\|\omega_{BH})+S(c)~,
\eeq
to leading order in the semiclassical limit. The above expression has the structure of a {\it generalized entropy}. The first term is defined using the modular generator $\hat h_{\omega_{BH}}$ and contributes to the ``area term''; the second term contributes to the ``quantum field theory'' entropy of the state $\phi_{BH}$ measured relative to the reference state. The term $S(c)$ drops out in the entropy differences we consider below. 

We now consider an inclusion $\widehat{\mathcal{A}}_B\subset\widehat{\mathcal{A}}_{BH}$. We denote the restriction of the state $\widehat{\phi}_{BH}$ by $\widehat{\phi}_{B}$, so the entropy associated to the subalgebra is given by
\begin{align}
S_{\tau_B}(\widehat\phi_{B})=-\langle\hat h_{\omega_{B}}\rangle-S_{\mathrm{rel}}(\phiB\|\omega_B)+S(c)~.
\end{align}
To relate the entropies on the algebra and subalgebra we use the following relation between the modular generators:\footnote{We left out the dressing of the cocycle for notational convenience, since it does not affect the further calculation. We refer to \eqref{eq:two-step h shift} for the exact relationship.}
\begin{equation}
\hat{h}_{\omega_B}-\hat{h}_{\omega_{BH}}=\log d_H+\log\left(\frac{d(\omega_B\circ E_I)}{d\omega_{BH}}\right)~,
\label{eq:h-shift relation}
\end{equation}
where $E_I$ is the conditional expectation from $\caBH$ to $\caB$. A detailed derivation of this relation will be given in section~\ref{subsec:canonical endo and trace rescaling}. If we choose the reference state to satisfy
\beq \label{eq:crossed-product_embedding}
\omega_B\circ E_I=\omega_{BH}~,
\eeq
the second term in \eqref{eq:h-shift relation} drops out and the difference of the renormalized entropies before and after the evaporation step evaluates to
\begin{equation}
\label{eq:DeltaSgen}
    \Delta S_{\mathrm{gen}}=-\log d_H-\Delta S_{\mathrm{rel}}~.
\end{equation}
The second contribution comes from the change in the relative entropy of the ``quantum field theory'' degrees of freedom:
\beq 
\Delta S_{\mathrm{rel}}=S_{\mathrm{rel}}(\phiB\|\omega_B) - S_{\mathrm{rel}}(\phiBH\|\omega_{BH})=-S_{\mathrm{rel}}(\phiBH\|\,\phiB\circ E_I)~,
\eeq
and follows from the Pythagorean identity for the $E_I$-invariant state $\omega_{BH}$.\footnote{A quick derivation follows by rewriting the relative entropy $S_{\mathrm{rel}}(\phiBH\|\omega_{BH})=-\phi_{BH}\left(\log \frac{d\omega_{BH}}{d\phiBH}\right)$, using the identity 
\beq \label{eq:identity_footnote}
\frac{d\omega_{BH}}{d\phiBH}= \frac{d\omega_{BH}}{d(\phiB\circ E_I)}\frac{d(\phiB\circ E_I)}{d\phiBH}=\frac{d(\omega_{B}\circ E_I)}{d(\phiB\circ E_I)}\frac{d(\phiB\circ E_I)}{d\phiBH}=\frac{d\omega_{B}}{d\phiB}\frac{d(\phiB\circ E_I)}{d\phiBH}~.
\eeq
Taking the logarithm and expectation value with respect to $\phiBH$ on both sides of \eqref{eq:identity_footnote} establishes the relation.}

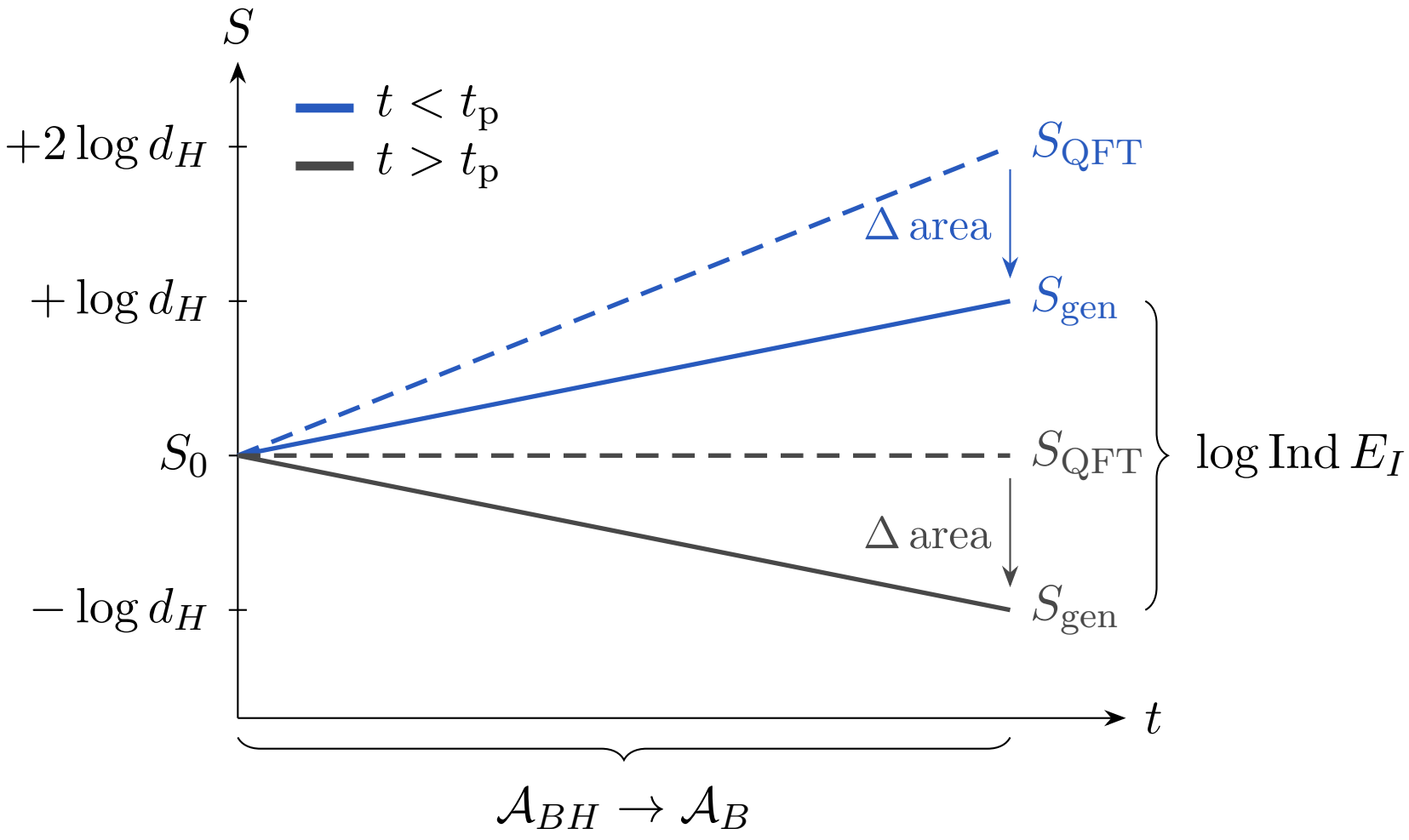
\begin{figure}[ht]
  \centering
\begin{tikzpicture}[>=Stealth, line width=0.9pt, font=\small]
  % --- parameters -------------------------------------------------------
  \def\L{6}      % horizontal extent = one evaporation step
  \def\d{1.2}    % vertical unit: one unit = log d_H
  \def\yb{-1.7}  % height of the time axis, in units of \d
  % palette shared with the other figures
  \definecolor{cpre}{RGB}{40,90,190}     % before the Page time (blue)
  \definecolor{cpost}{RGB}{72,72,72}     % after the Page time (dark grey)
  \tikzset{
    qft/.style={line width=1.0pt, dash pattern=on 5pt off 3pt},
    gen/.style={line width=1.0pt},
  }

  % --- axes -------------------------------------------------------------
  \draw[->, thin] (0,\yb*\d) -- (0,2.55*\d) node[above] {$S$};
  \draw[->, thin] (0,\yb*\d) -- (\L+0.9,\yb*\d) node[right] {$t$};
  \foreach \k/\lab in {-1/{{-}\log d_H}, 0/{S_0}, 1/{{+}\log d_H}, 2/{{+}2\log d_H}}{
    \draw[thin] (0.07,\k*\d) -- (-0.07,\k*\d) node[left] {$\lab$};
  }

  % one evaporation step
  \draw[thin, decorate, decoration={brace, mirror, amplitude=5pt}]
    (0,\yb*\d-0.15) -- (\L,\yb*\d-0.15)
    node[midway, below=7pt] {$\mathcal A_{BH}\to\mathcal A_B$};

  % --- before the Page time (blue) -----------------------------------------
  \draw[qft, cpre] (0,0) -- (\L,2*\d) node[right] {$S_{\mathrm{QFT}}$};
  \draw[gen, cpre] (0,0) -- (\L,\d)   node[right] {$S_{\mathrm{gen}}$};

  % --- after the Page time (grey) ------------------------------------------
  \draw[qft, cpost] (0,0) -- (\L,0)   node[right] {$S_{\mathrm{QFT}}$};
  \draw[gen, cpost] (0,0) -- (\L,-\d) node[right] {$S_{\mathrm{gen}}$};

  % --- decrease due to the state-independent area term --------------------
  \foreach \ytop/\col in {2/cpre, 0/cpost}{
    \draw[->, thin, \col, shorten >=5pt, shorten <=5pt]
      (\L,\ytop*\d) -- (\L,{(\ytop-1)*\d})
      node[midway, left, font=\footnotesize] {$\Delta\,\mathrm{area}$};
  }

  % --- gap between the two S_gen values ---------------------------------
  \draw[thin, decorate, decoration={brace, amplitude=5pt}]
    (\L+1.05,\d) -- (\L+1.05,-\d)
    node[midway, right=7pt] {$\log\operatorname{Ind}E_I$};

  % --- legend -----------------------------------------------------------
  \begin{scope}[shift={(0.45,2.25*\d)}]
    \draw[cpre, line width=2pt]  (0,0)     -- (0.45,0)     node[right, black] {$t<t_{\mathrm p}$};
    \draw[cpost, line width=2pt] (0,-0.45) -- (0.45,-0.45) node[right, black] {$t>t_{\mathrm p}$};
  \end{scope}
\end{tikzpicture}
  \caption{A Page curve for generalized entropy. We compare the generalized entropy over one step in the Hawking process $\mathcal A_{BH}\to\mathcal A_B$, measured relative to an arbitrary reference value $S_0$, before the Page time (blue) and after the Page time (grey) denoted by $t_{\rm p}$. In both regimes $S_{\rm gen}$ is obtained from
$S_{\rm QFT}$ by adding the state-independent area term, which decreases by
$\log d_H$ per step (vertical arrow). Before $t_{\mathrm p}$ the state satisfies
$\phi_{RH}=\phi_R\circ E'_H$: $S_{\rm QFT}$ grows by $2\log d_H$, so $S_{\rm gen}$ increases
by $\log d_H$. After $t_{\mathrm p}$ the state satisfies $\phi_{BH}=\phi_B\circ E_I$:
$S_{\rm QFT}$ stays constant, so $S_{\rm gen}$ decreases by $\log d_H$, reproducing the
Page curve. The two regimes differ by an amount $\log\Ind E_I=2\log d_H$, the change in entropy
due to the entanglement swap illustrated in figure~\ref{fig:conditions}.}
  \label{fig:page-curve}
\end{figure}

The first contribution in \eqref{eq:DeltaSgen} comes from the shift of the modular generator $\hat{h}_{\omega_{BH}}\rightarrow \hat{h}_{\omega_B}$, which results in a change of the ``area term'' in the generalized entropy interpretation. It is a direct consequence of the different normalization of the traces. Altogether,
\beq \label{eq:entropydifference_CP}
\boxed{\;\Delta S_{\mathrm{gen}}=\underbrace{-\log d_H}_{\text{area}}\ +\ \underbrace{S_{\mathrm{rel}}\big(\phiBH\,\big\|\,\phiB\circ E_I\big)}_{\text{QFT}}\;~.}
\eeq
Given the interpretation of \eqref{eq:generalized_entropy} in terms of generalized entropy, the decomposition has a simple interpretation:
\begin{itemize}
\item The entropy decreases by exactly $\log d_H$ in every evaporation step, independently of the state. This follows from the black hole Hilbert space shrinking by a fixed amount at each step of evaporation, and this loss is encoded in the rescaling of the trace, which will be shown in~\eqref{eq:onestep_trace}.
\item The relative entropy term never decreases. Its change, bounded by
\beq 
0 \, \leq\, S_{\mathrm{rel}}(\phiBH\|\phiB\circ E_I) \,\leq \, 2\log d_H~,
\eeq
measures how far the state of the emitted radiation is from being maximally mixed and uncorrelated with the remaining black hole. 
\end{itemize}
Whether the generalized entropy goes up or down under the transition $\widehat{\mathcal{A}}_{BH}\to \widehat{\mathcal{A}}_B$ is decided by the competition between these two terms, see figure \ref{fig:page-curve}. The above derivation realizes \eqref{eq:renormentdifvsrelent} in the crossed product algebra, and it makes manifest that  the constant $\log d_H$ comes from the change of modular generator $\hat{h}$ when restricting to the subalgebra through \eqref{eq:h-shift relation}. 

In particular, the lower and upper bounds for the change of relative entropy are saturated in the following two cases:
\paragraph{Case (i): $\phi_{BH}=\phi_B\circ E_I$.} The state of the black hole is invariant under the conditional expectation: the emitted system is maximally mixed and not entangled with the remaining black hole, so for a pure global state it is maximally entangled with the radiation. We then have
\beq
\Delta S_{\mathrm{rel}}=0~ \qquad \Rightarrow \qquad \Delta S_{\mathrm{gen}}=-\log d_H~.
\eeq
Emitting a Hawking pair in the system does not create new correlations, since its partners are already in the radiation. All that happens is that the remaining black hole Hilbert space decreases in size by a factor of $d_H$. This corresponds to the downward slope of the Page curve.

\paragraph{Case (ii): $\phiRH=\phiR\circ E_H'$.} The state of the radiation is invariant under the commutant conditional expectation: the emitted system is maximally mixed and not entangled with the early radiation, so for a pure global state it is maximally entangled with the remaining black hole. Using the Kosaki relation \eqref{eq:kosakirelation} this condition corresponds to $S_{\mathrm{rel}}(\phi_{BH}\|\phi_B\circ E_I)=2\log d_H$, which saturates the bound, and
\beq
\Delta S_{\mathrm{rel}}=+2\log d_H~ \qquad \Rightarrow \qquad \Delta S_{\mathrm{gen}}=+\log d_H~.
\eeq
The first term still decreases by $\log d_H$. However, the emitted system takes with it its maximal entanglement with the remaining black hole, and the relative entropy contribution increases by $2\log d_H$. This is the upward slope of the Page curve in our model.

The interpretation of the state-independent constant $\log d_H$ as coming from the area term in the  generalized entropy relies on a formal\footnote{Strictly speaking, such a split does not exist for the type III$_1$ algebra $\mathcal{A}_{BH}$, so the following expressions are heuristic.} split of the modular Hamiltonian into one-sided pieces,
\beq \label{eq:split mod}
H_{\omega_{BH}}\equiv -\log\frac{d\omega_{BH}}{d\omega_{BH}'}=H_{\omega_{BH}}^L-H_{\omega_{BH}}^R~.
\eeq
We use the notation $H_{\omega_{BH}}$ for the modular Hamiltonian associated to the state $\omega_{BH}$ to distinguish it from the modular generator $\hat{h}_{\omega_{BH}}$ that appears in the crossed product construction and implements the modular flow of $\omega_{BH}$. Their one-sided counterparts lead to a formal notion of density matrix for the ``quantum field theory'' degrees of freedom,
\beq 
\rho_{\omega_{BH}}^L=\frac{1}{Z_{\omega_{BH}}}e^{-H_{\omega_{BH}}^L} \in \mathcal{A}_{BH}~, \qquad \rho_{\omega_{BH}}^R=\frac{1}{Z_{\omega_{BH}}}e^{-H_{\omega_{BH}}^R} \in \mathcal{A}_{R}~.
\eeq
Interpreting the reference state $\omega_{BH}$ as the vacuum state, the normalization is set by the condition $\langle H_{\omega_{BH}}^L\rangle_{\omega_{BH}}=0$, which identifies the vacuum entanglement entropy with
\beq 
S_{\mathrm{QFT}}(\omega_{BH}) = \langle -\log \rho_{\omega_{BH}}^L\rangle_{\omega_{BH}}=\log Z_{\omega_{BH}}~.
\eeq
Using a similar split for the modular Hamiltonian of the state $\phi_{BH}$, the relative entropy term in \eqref{eq:generalized_entropy} thus formally decomposes as
\begin{align}
-S_{\mathrm{rel}}(\phi_{BH}\|\omega_{BH})&=\langle \log\rho_{\omega_{BH}}^L -\log\rho_{\phi_{BH}}^L \rangle_{\phi_{BH}} \nonumber \\
&=S_{\mathrm{QFT}}(\phi_{BH})-\log Z_{\omega_{BH}}-\langle H_{\omega_{BH}}^L\rangle_{\phi_{BH}}~.
\end{align}
In addition, the gravitational constraint identifies the area of the extremal surface as\footnote{The modular generator $\hat{h}_{\omega_{BH}}$ that appears in the crossed product construction commutes with all operators in $\mathcal{A}_{BH}$. In the gravitational constraint, it is interpreted as minus the asymptotic area of the black hole,
\begin{equation*}
\hat h_{\omega_{BH}} \quad \longleftrightarrow  \quad -\frac{\hat A_\infty}{4G_N}~.
\end{equation*}
} \cite{Faulkner:2024gst}
\beq
\frac{\hat A}{4G_N}=-\hat{h}_{\omega_{BH}}-H_{\omega_{BH}}^L~.
\eeq
Inserting this into \eqref{eq:generalized_entropy} gives the final expression
\beq \label{eq:S_gen}
S_{\tau_{BH}}(\widehat\phi_{BH})=\left\langle\frac{\hat A}{4G_N}\right\rangle_{\widehat\phi _{BH}}+S_{\mathrm{QFT}}(\phi_{BH})+S(c)-\log Z_{\omega_{BH}}~,
\eeq
which indeed takes the form of a generalized entropy up to a state-independent constant (i.e., the vacuum entanglement entropy). The individual terms in the above expression depend on the formal split, but their sum, which is given by \eqref{eq:generalized_entropy}, does not. This motivates our interpretation of \eqref{eq:entropydifference_CP} in terms of a difference of generalized entropies.

\subsection{Canonical endomorphism and trace rescaling}
\label{subsec:canonical endo and trace rescaling}

In this section, we will fix the state-independent constant that appears in the entropy difference formula. We will give an argument that relies on the existence of an algebraic operation associated to the algebra inclusion, the so-called {\it canonical endomorphism}. Starting from the map on the original type III$_1$ algebra, we will construct a lift to the modular crossed product algebra. By evaluating its action on the modular generator, we will argue that it fixes a natural relative normalization of the modular generators in the form of  equation~\eqref{eq:h-shift relation}.

\subsubsection{Inclusion of crossed product algebras}
We start from the crossed product algebra 
\begin{equation}
\widehat{\mathcal{A}}_{BH}\equiv \caBH\rtimes_{\omega_{BH}}\mathbb{R}~,
\end{equation}
and its commutant $(\widehat{\mathcal{A}}_{BH})'$ defined with respect to a Hilbert space $\widehat{\mathcal{H}}$. To be more explicit, given the Hilbert space $\mathcal{H}$ for $\mathcal{A}_{BH}$, the algebra $\widehat{\mathcal{A}}_{BH}$ is represented on the space of square-integrable $\mathcal{H}$-valued functions:  
\beq 
\widehat{\mathcal{H}}=L^2(\mathbb{R},\mathcal{H})\cong\mathcal{H}\otimes L^2(\mathbb{R})~.
\eeq
The operator $\hat{h}_{\omega_{BH}}$ acts by multiplication with $\mu$, and $\hat{t}$ as the derivative $\hat{t}=-i\,\partial_{\mu}$ in accordance with the commutator \eqref{eq:Htcommutator}. 
With this Hilbert space in mind, the commutant algebra $(\widehat{\mathcal{A}}_{BH})'$ is generated by the operators of the form

\begin{equation}
    a'\quad \text{and} \quad  \Delta_{\omega_{BH}}^{is}e^{-is\hat{h}_{BH}}~, \qquad \text{with} \qquad a'\in\caBH',\, s\in\mathbb{R}~.
\end{equation}
Given this representation of $(\widehat{\mathcal{A}}_{BH})'$, the modular conjugation associated to the state $\omega_{BH}$ on the crossed product algebra can be expressed in terms of the modular data of $\mathcal{A}_{BH}$ as\footnote{Here, we use the convention $J_{\omega_{BH}}\hat{t}J_{\omega_{BH}}=-\hat{t}$ and $J_{\omega_{BH}}\hat{h}_{\omega_{BH}}J_{\omega_{BH}}=\hat{h}_{\omega_{BH}}$, which is consistent with $[\hat h_{BH},\hat t]=i$ because $J_{\omega_{BH}}$ is antilinear. Together with $J_{\omega_{BH}}\Delta^{is}_{\omega_{BH}}J_{\omega_{BH}}=\Delta^{is}_{\omega_{BH}}$ for $s\in\mathbb{R}$, this gives $J_{\omega_{BH}}\Delta^{-i\hat t}_{\omega_{BH}}J_{\omega_{BH}}=\Delta^{i\hat t}_{\omega_{BH}}$, so that the two expressions in \eqref{eq:modconj_crossprod} agree. This also proves the identity $(\widehat{J}_{\omega_{BH}})^2=1$.}
\beq \label{eq:modconj_crossprod}
\widehat{J}_{\omega_{BH}}= J_{\omega_{BH}} \Delta^{i\hat{t}}_{\omega_{BH}}=\Delta^{-i\hat{t}}_{\omega_{BH}}J_{\omega_{BH}}~.
\eeq
One can readily evaluate the action of this modular conjugation on the generators of $\widehat{\mathcal{A}}_{BH}$. We have
\beq 
\widehat{J}_{\omega_{BH}}\Delta_{\omega_{BH}}^{-i\hat{t}}a\Delta_{\omega_{BH}}^{i\hat{t}}\widehat{J}_{\omega_{BH}}=J_{\omega_{BH}}aJ_{\omega_{BH}}~,
\eeq
and using \eqref{eq:BCH} it follows that
\begin{equation}
\widehat{J}_{\omega_{BH}}e^{is\hat{h}_{BH}}\widehat{J}_{\omega_{BH}}=J_{\omega_{BH}}\Delta_{\omega_{BH}}^{i\hat{t}}e^{is\hat{h}_{BH}}\Delta_{\omega_{BH}}^{-i\hat{t}}J_{\omega_{BH}}=\Delta_{\omega_{BH}}^{is}e^{-is\hat{h}_{BH}}~.
\end{equation}

Now we turn to the issue of lifting the \emph{canonical endomorphism} to the crossed product construction. As stated before, the inclusion $\mathcal{A}_B\subset\mathcal{A}_{BH}$ gives rise to the canonical endomorphism
\beq
\gamma(\cdot)\equiv J_{\omega_B}J_{\omega_{BH}}(\cdot) J_{\omega_{BH}}J_{\omega_B}~,
\eeq
where we have now taken care to specify with respect to which states the modular conjugations are defined, namely $J_{\omega_{BH}}$ and $J_{\omega_B}$ are defined with respect to $\omega_{BH}$ on $\mathcal{A}_{BH}$ and its restriction $\omega_{B}$ to $\mathcal{A}_B$, respectively. It maps $\mathcal{A}_{BH}$ into the subalgebra $\gamma(\mathcal{A}_{BH})\subset \mathcal{A}_{B}$. As explained in section \ref{subsec:encoding}, we can then define the Jones basic construction algebra from the inverse as $\cbBH =\gamma^{-1}(\ca_B)$, which gives rise to a series of inclusions called the Jones tower.

The canonical endomorphism maps the algebra $\mathcal{B}_{BH}$ isomorphically to the algebra $\mathcal{A}_B$; it carries operators over two steps in the Jones tower. The canonical endomorphism can equivalently be expressed in terms of the modular conjugations associated to the inclusion $\mathcal{A}_{BH}\subset \mathcal{B}_{BH}$.

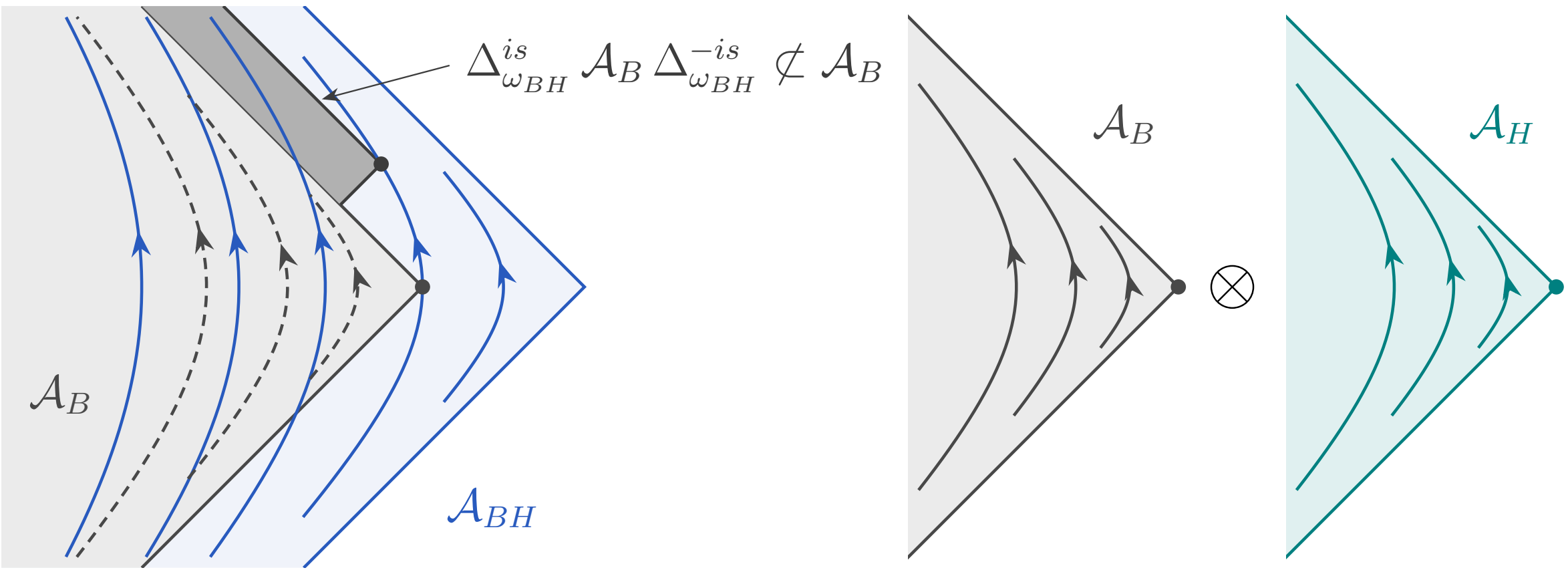
\begin{figure}[t]
  \centering
  \resizebox{\textwidth}{!}{%
\begin{tikzpicture}

%======================================================================
% (a)  -- wedges open to the left (drawn as right wedges, reflected x -> -x)
%======================================================================

\begin{scope}[xscale=-1]
  \def\a{1.5}   % distance of the small wedge's edge from the large wedge's edge
  \def\s{0.7}   % sample flow parameter
  \pgfmathsetmacro{\px}{\a*cosh(\s)}
  \pgfmathsetmacro{\pt}{\a*sinh(\s)}
  \pgfmathsetmacro{\um}{\px-\pt}
  \pgfmathsetmacro{\vp}{\px+\pt}
  \pgfmathsetmacro{\cx}{(\vp+\a)/2}
  \pgfmathsetmacro{\ct}{(\vp-\a)/2}

  \begin{scope}
    \clip (-0.6,-2.6) rectangle (5.4,2.6);

    % regions
    \fill[bhblue!7] (0,0) -- (2.6,2.6) -- (5.4,2.6) -- (5.4,-2.6) -- (2.6,-2.6) -- cycle;
    \fill[Bfill] (\a,0) -- ({\a+2.6},2.6) -- (5.4,2.6) -- (5.4,-2.6) -- ({\a+2.6},-2.6) -- cycle;
    \draw[bhblue, thick] (2.6,2.6) -- (0,0) -- (2.6,-2.6);
    \draw[Bline, thick] ({\a+2.6},2.6) -- (\a,0) -- ({\a+2.6},-2.6);

    % part of sigma_s(A_B) outside A_B
    \fill[leak!40] (\px,\pt) -- ({2.6+\um},2.6) -- ({2.6+\a},2.6) -- (\cx,\ct) -- cycle;
    \draw[leak, thick] ({2.6+\um},2.6) -- (\px,\pt) -- (\cx,\ct);

    % orbits of sigma^{omega_BH}
    \foreach \r in {0.75,1.5,2.4,3.2,4.1}{ \orbit[orbitBH]{0}{\r}{2.5} }
    % orbits of sigma^{omega_B}
    \foreach \r in {0.6,1.25,2.0}{ \orbit[orbitB]{\a}{\r}{2.5} }

    \fill[Bline] (\a,0) circle (2pt);
    \fill[leak] (\px,\pt) circle (2pt);
  \end{scope}

  \node[bhblue] at (0.85,-2.05) {$\mathcal A_{BH}$};
  \node[Bline] at (4.85,-1.0) {$\mathcal A_{B}$};
  \node[leak, anchor=west] (L) at (1.25,2.05) {$\Delta_{\omega_{BH}}^{is}\,\mathcal A_B\,\Delta_{\omega_{BH}}^{-is}\not\subset\mathcal A_B$};
  \draw[leak, -{Stealth}] (L.west) -- ({\px+0.55},{\pt+0.6});
\end{scope}

%======================================================================
% (b)
%======================================================================
\begin{scope}[xshift=3.0cm]
  \def\etacap{1.05}

  % A_B factor (edge at x = 2.5, opening to the left)
  \begin{scope}[xshift=2.5cm, xscale=-1]
    \clip (-0.1,-2.6) rectangle (2.5,2.6);
    \fill[Bfill] (0,0) -- (2.6,2.6) -- (2.6,-2.6) -- cycle;
    \draw[Bline, thick] (2.6,2.6) -- (0,0) -- (2.6,-2.6);
    \foreach \r in {0.45,0.95,1.5}{ \orbit[orbitBc]{0}{\r}{2.5} }
  \end{scope}
  \node[Bline] at (2.0,1.5) {$\mathcal A_B$};
  \fill[Bline] (2.5,0) circle (2pt);

  \node[font=\Large] at (3.0,0) {$\otimes$};

  % A_H factor (edge at x = 6.0, opening to the left)
  \begin{scope}[xshift=6.0cm, xscale=-1]
    \clip (-0.1,-2.6) rectangle (2.5,2.6);
    \fill[hpurple!12] (0,0) -- (2.6,2.6) -- (2.6,-2.6) -- cycle;
    \draw[hpurple, thick] (2.6,2.6) -- (0,0) -- (2.6,-2.6);
    \foreach \r in {0.45,0.95,1.5}{ \orbit[orbitH]{0}{\r}{2.5} }
  \end{scope}
  \node[hpurple] at (5.5,1.5) {$\mathcal A_H$};
  \fill[hpurple] (6.0,0) circle (2pt);

\end{scope}

\end{tikzpicture}%
  }
  \caption{Restricting modular flows. Left: Nested wedge algebras $\mathcal A_B\subset\mathcal A_{BH}$ for which the modular flow associated to the state $\omega_{BH}$ is a geometric boost. The modular flow for $\omega_{BH}$ (solid) and $\omega_B=\omega_{BH}|_{\mathcal A_B}$
  (dashed) are not related to each other by restriction.
  Right: Example of an algebra $\mathcal A_{BH}=\mathcal A_B\otimes\mathcal A_H$ with state $\omega_{BH}=\omega_B\circ E_I$, obtained from the conditional expectation
  $E_I:\mathcal A_{BH}\to\mathcal A_B$ given by $E_I(a\otimes b)=\omega_H(b)\,a$. In this case, the modular flow of the state $\omega_{B}$ is obtained by restricting the modular flow of the state $\omega_{BH}$ to the subalgebra $\mathcal{A}_B$.}
  \label{fig:modular-flow-subalgebra}
\end{figure}

We want to construct a map that does the same for the algebras we consider after the modular crossed product construction has been applied to them. An immediate and important subtlety is that an inclusion of algebras need not give rise to an inclusion of crossed product algebras, since there is in general no simple relation between the modular flows of $\omega_{BH}$ and $\omega_B$. In particular, the modular flow of $\omega_{BH}$ generally does not leave $\mathcal{A}_B$ invariant, see figure \ref{fig:modular-flow-subalgebra}. As mentioned before, a sufficient condition for an inclusion of crossed product algebras to exist is that there is a conditional expectation:
\beq
E_I:\mathcal{A}_{BH}\to \mathcal{A}_B~.
\eeq
We can then use $E_I$ to extend $\omega_{B}$ to a state $\omega_{B}\circ E_I$ on $\mathcal{A}_{BH}$. A crucial property is that the modular flow of $\omega_B\circ E_I$, restricted to $\mathcal{A}_{B}$, agrees with that of $\omega_B$, which follows from the bimodule property of $E_I$ (see appendix~\ref{sec:appendixB}). Hence, dressing an operator of $\mathcal{A}_B$ with respect to $\Delta_{\omega_B}$ or $\Delta_{\omega_B\circ E_I}$ leads to the same result, which then implies
\beq
\mathcal{A}_{B} \rtimes_{\omega_{B}}\mathbb{R} \subset \mathcal{A}_{BH} \rtimes_{\omega_{B}\circ  E_I}\mathbb{R}~.
\eeq
This motivates choosing the reference states $\omega_B$ and $\omega_{BH}$ to satisfy \eqref{eq:crossed-product_embedding}. 

However, for a general state $\omega_{BH}$, we can still establish an inclusion of crossed product algebras, provided we construct a suitable embedding map. It makes use of a unitary that is itself an element of the algebra \cite{takesaki2003theory2,witten2022gravity}, and is  constructed from the \emph{Connes cocycle derivative}. To be precise, the two crossed products are identified as\footnote{Due to a difference in conventions for representing the crossed product, the isomorphism in \cite{witten2022gravity} is written in terms of the Connes cocycle of the commutant algebra $\mathcal{A}_{BH}'$.}
\beq \label{eq:isomorphism_crossed}
\mathcal{A}_{BH} \rtimes_{\omega_{BH}} \mathbb{R} = \left(\frac{d\omega_{BH}}{d(\omega_{B}\circ  E_I)}\right)^{-i\hat{t}}\left( \mathcal{A}_{BH} \rtimes_{\omega_{B}\circ  E_I} \mathbb{R}\right) \left(\frac{d\omega_{BH}}{d(\omega_{B}\circ  E_I)}\right)^{i\hat{t}}~.
\eeq
The generators are identified according to
\begin{align} \label{eq:generatormap}
\Delta^{-i\hat{t}}_{\omega_{B}\circ E_I}\, a\, \Delta^{i\hat{t}}_{\omega_{B}\circ E_I}\ &\to \ \Delta^{-i\hat{t}}_{\omega_{BH}}\, a\, \Delta^{i\hat{t}}_{\omega_{BH}}  ~, \\
e^{is \hat{h}_{\omega_B\circ E_I}} \ &\to \  \Delta^{-i\hat{t}}_{\omega_{BH}}\, \left(\frac{d(\omega_{B}\circ  E_I)}{d\omega_{BH}}\right)^{is}\, \Delta^{i\hat{t}}_{\omega_{BH}}  \,e^{is \hat{h}_{\omega_{BH}}}~,
\end{align}
where the operator multiplying $e^{is \hat{h}_{\omega_{BH}}}$ is a dressed version of the Connes cocycle.

\subsubsection{Lifting the canonical endomorphism} 

We now have all the ingredients for lifting the canonical endomorphism $\gamma$ to the crossed product algebra 
\beq 
\widehat{\mathcal{B}}_{BH}\equiv \cb_{BH}\rtimes_{\psi_{BH}}\mathbb{R}~,
\eeq
with generators $\Delta_{\psi_{BH}}^{-i\hat{t}}b\Delta_{\psi_{BH}}^{i\hat{t}}$ with $b \in \cb_{BH}$ and $e^{is\hat{h}_{\psi_{BH}}}$. We will denote the lift of the canonical endomorphism by $\widehat{\gamma}$. The state $\psi_{BH}$ is defined by the condition:
\beq
\omega_B = \psi_{BH}\circ\gamma^{-1}~.
\label{eq: recovery_condition}
\eeq
Physically, $\psi_{BH}$ is the state on $\mathcal{B}_{BH}$ that recovers the expectation values of operators in $\mathcal{A}_B$, in the sense that
\begin{equation}
\psi_{BH}(b)=\omega_B\big(\gamma(b)\big)~, \qquad b\in\mathcal{B}_{BH}~,
\end{equation}
i.e., $\omega_B$ is evaluated on the shifted operators $\gamma(b)\in \mathcal{A}_B$. In general $\omega_B$ differs from the restriction of $\psi_{BH}$ to $\mathcal{A}_B$, but if we take the vector representative of $\psi_{BH}$ to be a common cyclic and separating vector for the inclusion $\mathcal{A}_{BH}\subset \mathcal{B}_{BH}$, the canonical endomorphism leaves that state invariant \cite{longo1989index}, so both agree.

The natural proposal for $\widehat{\gamma}$ is to conjugate with the modular conjugations \eqref{eq:modconj_crossprod} of the respective crossed product algebras. However, $\widehat{J}_{\psi_{BH}}$ and $\widehat{J}_{\omega_{BH}}$ are defined with respect to different states, so before composing them, we have to find a suitable embedding of crossed product algebras. Using a version of \eqref{eq:isomorphism_crossed} for the algebra inclusion $\mathcal{A}_{BH}\subset \mathcal{B}_{BH}$, this is achieved by the embedding unitary:
\beq
\left( \frac{d(\omega_{BH} \circ E_H)}{d\psi_{BH}}\right)^{-i\hat{t}} ~,
\label{eq:embedding map}
\eeq
which implements the change of state from $\psi_{BH}$ to $\omega_{BH} \circ E_H$ on the crossed product. We use the conditional expectation 
\beq 
E_H:\cbBH\rightarrow\caBH~,
\eeq
to extend the state $\omega_{BH}$ to the algebra $\cbBH$. This ensures that the algebra $\widehat{\mathcal{A}}_{BH}$ is embedded into the algebra $\widehat{\mathcal{B}}_{BH}$. The canonical endomorphism of the crossed product is then given by
\beq
\label{eq:crossproduct shift}
\boxed{\widehat{\gamma}\equiv \mathrm{Ad}\,\widehat{\Gamma}^{\dagger}~, \qquad  \widehat{\Gamma}\equiv  \widehat{J}_{\psi_{BH}}\,\left( \frac{d(\omega_{BH} \circ E_H)}{d\psi_{BH}}\right)^{i\hat{t}}\,\widehat{J}_{\omega_{BH}}\,\left( \frac{d(\omega_{BH} \circ E_H)}{d\psi_{BH}}\right)^{-i\hat{t}}~,}~   
\eeq
where $\widehat{\Gamma}$ is composed of two antiunitary and two unitary operations, and is therefore unitary.

Let us evaluate the action of \eqref{eq:crossproduct shift} on the generators. We start with a computation of $\widehat{\gamma}(e^{is\hat{h}_{\psi_{BH}}})$. We will work through the four conjugations that appear in \eqref{eq:crossproduct shift} from left to right. Firstly, conjugating with $\widehat{J}_{\psi_{BH}}$ maps $e^{is\hat{h}_{\psi_{BH}}}$ to $\Delta_{\psi_{BH}}^{is}e^{-is\hat{h}_{\psi_{BH}}}\in(\widehat{\mathcal{B}}_{BH})'$ by construction. Then, conjugating with the unitary~\eqref{eq:embedding map} leads to the following expression:
\begin{equation}
\begin{aligned} \label{eq:equation1}
    \left( \frac{d(\omega_{BH} \circ E_H)}{d\psi_{BH}}\right)^{-i\hat{t}} \Delta_{\psi_{BH}}^{is}e^{-is\hat{h}_{\psi_{BH}}} \left( \frac{d(\omega_{BH} \circ E_H)}{d\psi_{BH}}\right)^{i\hat{t}}&\\
    =\left(\frac{d(\omega_{BH}\circ E_H)}{d\psi_{BH}'}\right)^{is}e^{-is\hat h_{\psi_{BH}}}~,&
\end{aligned}
\end{equation}
where we have used the relation $\Delta_{\psi_{BH}}^{is}e^{-is\hat{h}_{\psi_{BH}}} = \Delta_{\psi_{BH}}^{-i\hat{t}}e^{-is\hat{h}_{\psi_{BH}}}\Delta_{\psi_{BH}}^{i\hat{t}}$  combined with the chain rule identity
\beq 
\left( \frac{d(\omega_{BH} \circ E_H)}{d\psi_{BH}}\right)^{-i\hat{t}}\left(\frac{d\psi_{BH}}{d\psi_{BH}'}\right)^{-i\hat{t}}=\left( \frac{d(\omega_{BH} \circ E_H)}{d\psi_{BH}'}\right)^{-i\hat{t}}~.
\eeq

Next, we conjugate the right-hand side of \eqref{eq:equation1} with $\widehat{J}_{\omega_{BH}}$. Writing $\widehat{J}_{\omega_{BH}}=\Delta_{\omega_{BH}}^{-i\hat t}J_{\omega_{BH}}$, we use the following relation for an antiunitary $J$ acting on the spatial derivative:
\beq 
J\left(\frac{d\sigma}{d\psi'}\right)^{is}J=\left(\frac{d\psi'^{J}}{d\sigma^{J}}\right)^{is}~,
\eeq
where $\sigma^{J}=\sigma(J(\cdot)^{\dagger} J)$ and $\psi'^{J}=\psi'(J(\cdot )^{\dagger}J)$. With the choice $J=J_{\omega_{BH}}, \sigma=\omega_{BH}\circ E_H$ and $\psi'=\psi_{BH}'$ in the above relation, it is easy to see that the transformed states are given by
\beq 
\psi'^J=\psi_{BH}'(J_{\omega_{BH}}(\cdot)^{\dagger} J_{\omega_{BH}})=\psi_{BH}(J_{\psi_{BH}}J_{\omega_{BH}}(\cdot) J_{\omega_{BH}}J_{\psi_{BH}})=\psi_{BH}\circ \gamma^{-1} = \omega_{B}~,
\eeq
and 
\beq 
\sigma^J=\omega_{BH}\circ E_H(J_{\omega_{BH}}(\cdot)^{\dagger} J_{\omega_{BH}})= \omega_{BH}'\circ E_H'~,
\eeq
respectively. This leads to the following identity:
\begin{equation} \label{eq:equation2}
 J_{\omega_{BH}}\left(\frac{d(\omega_{BH}\circ E_H)}{d\psi_{BH}'}\right)^{is}e^{-is\hat h_{\psi_{BH}}}J_{\omega_{BH}}=\left(\frac{d\omega_B}{d(\omega_{BH}'\circ E_H')}\right)^{is} e^{is\hat h_{\psi_{BH}}}~.  
\end{equation}

We now use that the conditional expectation $E_I$ has finite index. The corresponding Kosaki relation reads:
\beq 
\frac{d\omega_{B}}{d(\omega_{BH}'\circ E_H')} = \Ind E_I \,\frac{d(\omega_{B}\circ E_I)}{d\omega_{BH}'}~.
\eeq
Conjugating \eqref{eq:equation2} with $\Delta_{\omega_{BH}}^{-i\hat t}$ then leads to:
\begin{equation}
\begin{aligned}
\Delta_{\omega_{BH}}^{-i\hat t}(\Ind E_I)^{is}\left(\frac{d(\omega_B\circ E_I)}{d\omega_{BH}'}\right)^{is} e^{is\hat h_{\psi_{BH}}}\Delta_{\omega_{BH}}^{i\hat t}&\\
=(\Ind E_I)^{is}\Delta_{\omega_{BH}}^{-i\hat t}\left(\frac{d(\omega_B\circ E_I)}{d\omega_{BH}}\right)^{is}\Delta_{\omega_{BH}}^{i\hat t}e^{is\hat h_{\psi_{BH}}}~,&
\end{aligned}
\end{equation}
where we have used the relation $\Delta_{\omega_{BH}}^{-i\hat t}e^{is\hat h_{\psi_{BH}}}\Delta_{\omega_{BH}}^{i\hat t}=\Delta_{\omega_{BH}}^{-is}e^{is\hat h_{\psi_{BH}}}$. 

Finally, by conjugating with the unitary~\eqref{eq:embedding map}, we obtain our final expression for the image under the canonical endomorphism
\begin{equation}
\begin{aligned}
   \widehat{\gamma}(e^{is\hat h_{\psi_{BH}}})&=(\Ind E_I)^{is}\Delta_{\psi_{BH}}^{-i\hat t}\left(\frac{d(\omega_B\circ E_I)}{d\omega_{BH}}\right)^{is}\left( \frac{d(\omega_{BH} \circ E_H)}{d\psi_{BH}}\right)^{is}\Delta_{\psi_{BH}}^{i\hat t}e^{is\hat h_{\psi_{BH}}}\\
   &=(\Ind E_I)^{is}\Delta_{\psi_{BH}}^{-i\hat t}\left(\frac{d(\omega_B\circ E_{\gamma})}{d\psi_{BH}}\right)^{is}\Delta_{\psi_{BH}}^{i\hat t}e^{is\hat h_{\psi_{BH}}}~, 
   \label{eq:cross_lift}
\end{aligned}
\end{equation}
where we have introduced the composite conditional expectation from $\cbBH$ to $\caB$, denoted by 
\beq 
E_{\gamma}\equiv E_I\circ E_H~.
\eeq
Differentiating the above relation at $s=0$, the corresponding Hamiltonians transform as:
\begin{equation}
\boxed{\widehat{\gamma}(\hat h_{\psi_{BH}})-\hat h_{\psi_{BH}}=\log\Ind E_I+\log\left(\Delta_{\psi_{BH}}^{-i\hat t}\left(\frac{d(\omega_B\circ E_{\gamma})}{d\psi_{BH}}\right)\Delta_{\psi_{BH}}^{i\hat t}\right)~.}
\label{eq:two-step h shift}
\end{equation} 

In a similar fashion, one can derive the action on the dressed operators $\Delta_{\psi_{BH}}^{-i\hat{t}}b\Delta_{\psi_{BH}}^{i\hat{t}}$ with $b \in \cb_{BH}$. The canonical endomorphism acts as 
\beq 
\widehat{\gamma}(\Delta_{\psi_{BH}}^{-i\hat{t}}b\Delta_{\psi_{BH}}^{i\hat{t}}) = \Delta_{\psi_{BH}}^{-i\hat{t}}\gamma (b)\Delta_{\psi_{BH}}^{i\hat{t}}~.
\eeq
This shows that the map $\widehat{\gamma}$ is indeed a lift of the map $\gamma$ to the crossed product algebras. The above result agrees with the one derived by Izumi in \cite{izumi2001canonicalextensionendomorphismstype}.

\subsubsection{Rescaling of the trace}

We will now argue that the canonical endomorphism gives rise to a natural choice of normalization for the trace. One of the main reasons for introducing the crossed product is that it admits a semifinite trace, and corresponding renormalized entropies. The relation \eqref{eq:two-step h shift} derived above explicitly explains how the canonical endomorphism rescales the trace in the crossed product algebras, which introduces a state-independent constant in the entropy formulas.

The trace on the crossed product algebra $\widehat{\mathcal{B}}_{BH}$ can be expressed in terms of the state $\psi_{BH}$ as
\beq \label{eq:trace_def}
\tau(\widetilde{a}) =\int_{-\infty}^{\infty} d\mu\, e^{-\mu} \,\psi_{BH}\big(a(\mu)\big)~,
\eeq
where $a(\mu)$ is the component of the operator $\widetilde a$ at eigenvalue $\mu$ of $\hat h_{\psi_{BH}}$. The trace is closely related to the \emph{dual weight} associated to $\psi_{BH}$ which is defined as
\beq 
\widetilde\psi_{BH}(\widetilde a)\equiv\int d\mu\,\psi_{BH}(a(\mu))~,
\eeq
and naturally extends $\psi_{BH}$ to the crossed product by integrating over the spectrum of $\hat h_{\psi_{BH}}$. Comparing the two expressions shows that $\hat h_{\psi_{BH}}$ is the logarithm of the density matrix of the dual weight
\beq \label{eq:dual_density}
\frac{d\widetilde{\psi}_{BH}}{d\tau}=e^{\hat h_{\psi_{BH}}}~.
\eeq
This formula shows that shifting $\hat h_{\psi_{BH}}$ by a constant changes the normalization of the trace. 

If we make a choice for the generator $\hat h_{\psi_{BH}}$, formula   \eqref{eq:two-step h shift} leads to a natural choice for the generator $\hat{h}_{\omega_B}$ on the subalgebra $\widehat{\mathcal{A}}_{B}$, namely by setting 
\beq 
\hat{h}_{\omega_B} = \widehat{\gamma}(\hat{h}_{\psi_{BH}})~.
\eeq
We then define the trace $\tau_B$ on the algebra $\widehat{\mathcal{A}}_B$, in terms of the generator $\hat h_{\omega_B}$ as
\begin{equation}
    \frac{d\widetilde\omega_B}{d \tau_{B}}=e^{\hat h_{\omega_B}}~.
\end{equation}
This directly indicates a rescaling of the trace. Using the relation \eqref{eq:cross_lift} and the fact that the dressed cocycle agrees with the cocycle associated to the dual weights \cite{takesaki2003theory2}, we find that
\beq 
\frac{d\widetilde\omega_B}{d \tau_{B}}= \textrm{Ind}E_I\, \frac{d\widetilde{\chi}_{BH}}{d\widetilde{\psi}_{BH}}\frac{d\widetilde\psi_{BH}}{d\tau} = \textrm{Ind}E_I\, \frac{d\widetilde{\chi}_{BH}}{d\tau}=\textrm{Ind}E_I\, \frac{d\widetilde\omega_{B}}{d \tau}~,
\eeq
where $\chi_{BH}= \omega_{B}\circ E_{\gamma}$ and we used the invariance of the trace under the conditional expectation at the last equality. It follows that
\beq 
\tau_{B}=(\Ind E_I)^{-1} \tau\big|_{\widehat{\mathcal{A}}_B}~.
\eeq

A similar relation holds with respect to the trace $\tau_{BH}$ on the intermediate algebra $\widehat{\mathcal{A}}_{BH}$. The rescaling of the trace that occurs between $\tau$ and $\tau_B$ should be distributed equally between a rescaling from $\tau$ to $\tau_{BH}$ and a rescaling from $\tau_{BH}$ to $\tau_{B}$, as follows naturally from the index relation
\beq 
\Ind E_{\gamma} = \Ind{E_I} \cdot \Ind E_H = (\Ind{E_I})^2~.
\eeq
We thus find the following relative normalizations:\footnote{Alternatively, one can  decompose the canonical endomorphism in terms of two unitary operators \cite{longo1989index}, rescale the trace according to each of the endomorphisms, and thus recover \eqref{eq:onestep_trace}.}
\beq \label{eq:onestep_trace}
\boxed{\tau_{B}=\frac{1}{d_H}\,\tau_{BH}\big|_{\widehat{\mathcal{A}}_B}~, \qquad \tau_{BH}=\frac{1}{d_H}\tau\big|_{\widehat{\mathcal{A}}_{BH}}~, \qquad d_H=\sqrt{\Ind E_I}~.}
\eeq
In this way, the canonical endomorphism introduces a natural normalization for the trace on the subalgebra $\widehat{\mathcal{A}}_B$ compared to the one on $\widehat{\mathcal{A}}_{BH}$, which was introduced in \eqref{eq:relative_normalization}. This explains the term $-\log d_H$ in our formula for $\Delta S$ in  \eqref{eq:renormentdifvsrelent} from the perspective of the information transfer.

\section{Discussion}
In this paper, we have introduced an entropic quantity to measure the amount of information transferred during an evaporation step in the infinite-dimensional Yoshida--Kitaev protocol of \cite{Corbeel:2026xqb}. The entropic quantity introduced here is well defined for von Neumann algebras of all types, under the assumption that the inclusion has finite index. In the present setting, this is a physically motivated assumption, as we wish to extract only a finite amount of information from the black hole at each evaporation step. We showed that the entropic quantity can be expressed as a difference of renormalized entropies associated to the algebra inclusion, provided we have a well-defined trace. We then derived the conditions on the state for which this finite entropy difference is maximized or minimized, corresponding to the situation before and after the Page time, when the entropy change is positive and negative, respectively. The condition on the state that leads to an increase in the entropy coincides with the state before decoding in \cite{Corbeel:2026xqb}, whereas the condition after the Page time coincides with that on the state after decoding. In this sense, the canonical shift, which implements the algebraic information transfer, leads to a decrease of the amount of information in the black hole system. This shows explicitly how entanglement plays the role of a resource in our information recovery protocol. 

Making use of the modular crossed product construction, we have evaluated the entropic quantity for an inclusion of type III$_1$ von Neumann algebras. We then gave an interpretation in terms of a difference of generalized entropies before and after the evaporation step, and showed that this expression agrees with the general expression derived in section \ref{sec:pagecurve}. In addition, we discussed our entropy formula in terms of the area term and the QFT entropy separately. The change in the area term is given by a state-independent negative contribution that arises from a relative rescaling of the traces on the two crossed product algebras. This is consistent with the physical picture that, as the black hole loses energy, the number of degrees of freedom associated with it decreases. The change in the QFT entropy, on the other hand, takes values between $0$ and $2\log d_H$, depending on the entanglement structure of the state. Before the Page time, the evaporation step reveals new entanglement between the emitted radiation and the remaining black hole. After the Page time, when the newly emitted radiation is maximally entangled with the early radiation, this contribution vanishes. This is summarized in the following formula: 
\beq
\Delta S_{\mathrm{gen}}=\underbrace{-\log d_H}_{\text{area}}\ +\ \underbrace{S_{\mathrm{rel}}\big(\phiBH\,\big\|\,\phiB\circ E_I\big)}_{\text{QFT}}\;~.
\eeq

\begin{figure}[t]
  \centering
\begin{tikzpicture}[scale=1.25, line width=0.8pt, font=\footnotesize, >=Stealth]
  % --- parameters (same geometry as the canonical-shift diagram) ------------
  \def\H{4.2}     % height
  \def\h{2.1}     % half height
  \def\xB{2.1}    % edge of A_B
  \def\xBBH{4.1}  % edge of B_BH
  \pgfmathsetmacro{\W}{\xBBH+\h}
  \def\nwig{48}
  \definecolor{abcol}{RGB}{235,235,235}   % A_B fill (light grey)
  \definecolor{abtxt}{RGB}{72,72,72}      % A_B lines/text (dark grey)
  \definecolor{bbhcol}{RGB}{240,243,250}  % B_BH fill (light blue)
  \definecolor{bbhtxt}{RGB}{40,90,190}    % B_BH lines/text (blue)
  \pgfmathsetmacro{\seg}{\W/\nwig}
  \tikzset{
    singdec/.style={decoration={snake, amplitude=0.7pt, segment length=\seg cm}},
    obs/.style={line width=0.9pt, postaction={decorate,decoration={markings,
        mark=at position 0.8 with {\arrow{Stealth[length=1.8mm]}}}}},
  }
  % clock: \clock{x}{y}{colour}{hand angle}
  \newcommand{\clock}[4]{%
    \fill[white] (#1,#2) circle (0.2);
    \draw[#3, line width=0.7pt] (#1,#2) circle (0.2);
    \foreach \a in {0,90,180,270}
      \draw[#3, line width=0.5pt] ({#1+0.155*cos(\a)},{#2+0.155*sin(\a)}) -- ({#1+0.2*cos(\a)},{#2+0.2*sin(\a)});
    \draw[#3, line width=0.9pt] (#1,#2) -- ({#1+0.14*cos(#4)},{#2+0.14*sin(#4)});
    \fill[#3] (#1,#2) circle (0.8pt);}

  % --- regions, clipped to the wiggly singularities -------------------------
  \begin{scope}
    \clip (0,0) decorate[singdec]{-- (\W,0)} -- (\W,\H)
                decorate[singdec]{-- (0,\H)} -- cycle;
    \fill[bbhcol] (0,-0.1) -- (0,\H+0.1) -- (\xBBH-\h-0.1,\H+0.1) -- (\xBBH,\h)
                  -- (\xBBH-\h-0.1,-0.1) -- cycle;
    \fill[abcol]  (0,-0.1) -- (0,\H+0.1) -- (\xB-\h-0.1,\H+0.1) -- (\xB,\h)
                  -- (\xB-\h-0.1,-0.1) -- cycle;
  \end{scope}

  % --- wedge boundaries -----------------------------------------------------
  \def\xBH{3.1}   % edge of A_BH (dotted)
  \draw (\xB-\h,\H) -- (\xB+\h,0)      (\xB-\h,0) -- (\xB+\h,\H);
  \draw (\xBBH-\h,\H) -- (\xBBH+\h,0)  (\xBBH-\h,0) -- (\xBBH+\h,\H);
  \draw[dotted, line width=0.7pt] (\xBH-\h,\H) -- (\xBH,\h) -- (\xBH-\h,0);
  \draw[dotted, line width=0.7pt] (\xBH+\h,\H) -- (\xBH,\h) -- (\xBH+\h,0);

  % --- boundaries and singularities -----------------------------------------
  \draw (0,0) -- (0,\H)  (\W,0) -- (\W,\H);
  \draw[decorate, singdec] (0,0) -- (\W,0);
  \draw[decorate, singdec] (\W,\H) -- (0,\H);

  % --- observers on boost orbits, carrying clocks ---------------------------
  \def\r{0.5}
  \draw[obs, abtxt]  plot[domain=-1.5:1.5, samples=40] ({\xB-\r*cosh(\x)},{\h+\r*sinh(\x)});
  \draw[obs, bbhtxt] plot[domain=-1.5:1.5, samples=40] ({\xBBH-\r*cosh(\x)},{\h+\r*sinh(\x)});
  \clock{\xB-\r}{\h}{abtxt}{90}
  \clock{\xBBH-\r}{\h}{bbhtxt}{90}

  % --- the lifted shift: a translation of the wedges ----------------------
  % straight arrow from clock to clock
  \draw[->, line width=0.8pt, shorten <=2.5pt, shorten >=2.5pt] (\xBBH-\r-0.2,\h) -- (\xB-\r+0.2,\h)
    node[midway, below=1pt, fill=bbhcol, inner sep=1.5pt] {$\widehat{\gamma}$};

  % --- observer register: energy of the clock, shifted by the lift --------
  \begin{scope}[yshift=-1.75cm]
    \def\cg{3.9}   % centre of the grey distribution
    \def\cb{2.3}   % centre of the blue distribution (shifted down in energy)
    \draw[->, thin] (0.3,0) -- (\W-0.3,0) node[right] {$\mu$};
    \fill[abcol] plot[domain=\cg-1.3:\cg+1.3, samples=60] (\x,{0.85*exp(-((\x-\cg)/0.45)^2)}) -- cycle;
    \draw[abtxt, line width=0.8pt] plot[domain=\cg-1.3:\cg+1.3, samples=60] (\x,{0.85*exp(-((\x-\cg)/0.45)^2)});
    \fill[bbhcol] plot[domain=\cb-1.3:\cb+1.3, samples=60] (\x,{0.85*exp(-((\x-\cb)/0.45)^2)}) -- cycle;
    \draw[bbhtxt, line width=0.8pt] plot[domain=\cb-1.3:\cb+1.3, samples=60] (\x,{0.85*exp(-((\x-\cb)/0.45)^2)});
    \draw[->, line width=0.8pt, shorten <=2pt, shorten >=2pt] (\cb,1.0) -- (\cg,1.0)
      node[midway, above=1pt] {$\log\operatorname{Ind}E_I$};
  \end{scope}

  % --- labels ---------------------------------------------------------------
  \node at ({\xB/3},\h) {$\mathcal{A}_B$};
  \node[rotate=-45] at (\xBH-\h+0.22,\H-0.72)  {$\mathcal{A}_{BH}$};
  \node[rotate=-45] at (\xBBH-\h+0.22,\H-0.72) {$\mathcal{B}_{BH}$};
  \node[rotate=45]  at (\xBH+\h-0.22,\H-0.72)  {$\mathcal{B}_{RH}$};
  \node at ({(\xBBH+2*\W)/3},\h) {$\mathcal{A}_{RH}$};
\end{tikzpicture}
\caption{Pictorial depiction of the crossed product lift $\widehat{\gamma}$ of the canonical
endomorphism $\gamma$. Each algebra is dressed by a modular ``clock'' according to $\Delta^{-i\hat t}(\cdot)\Delta^{i\hat t}$, whose Hamiltonian is the auxiliary generator $\hat h$ with energy variable $\mu$. On the spacetime algebras,
$\widehat{\gamma}$ acts as the canonical endomorphism $\gamma: \mathcal B_{BH}\to\mathcal A_B$ (top).
On the auxiliary ``clock'' algebra, $\widehat{\gamma}$ shifts
the Hamiltonian, $\hat h\mapsto\hat h+\log\operatorname{Ind}E_I$, moving the energy
distribution in $\mu$ (bottom). Consequently, this shift rescales the trace on the crossed product and hence
changes the entropy by the same amount for every state.}
\label{fig:crossed-product-shift}
\end{figure}
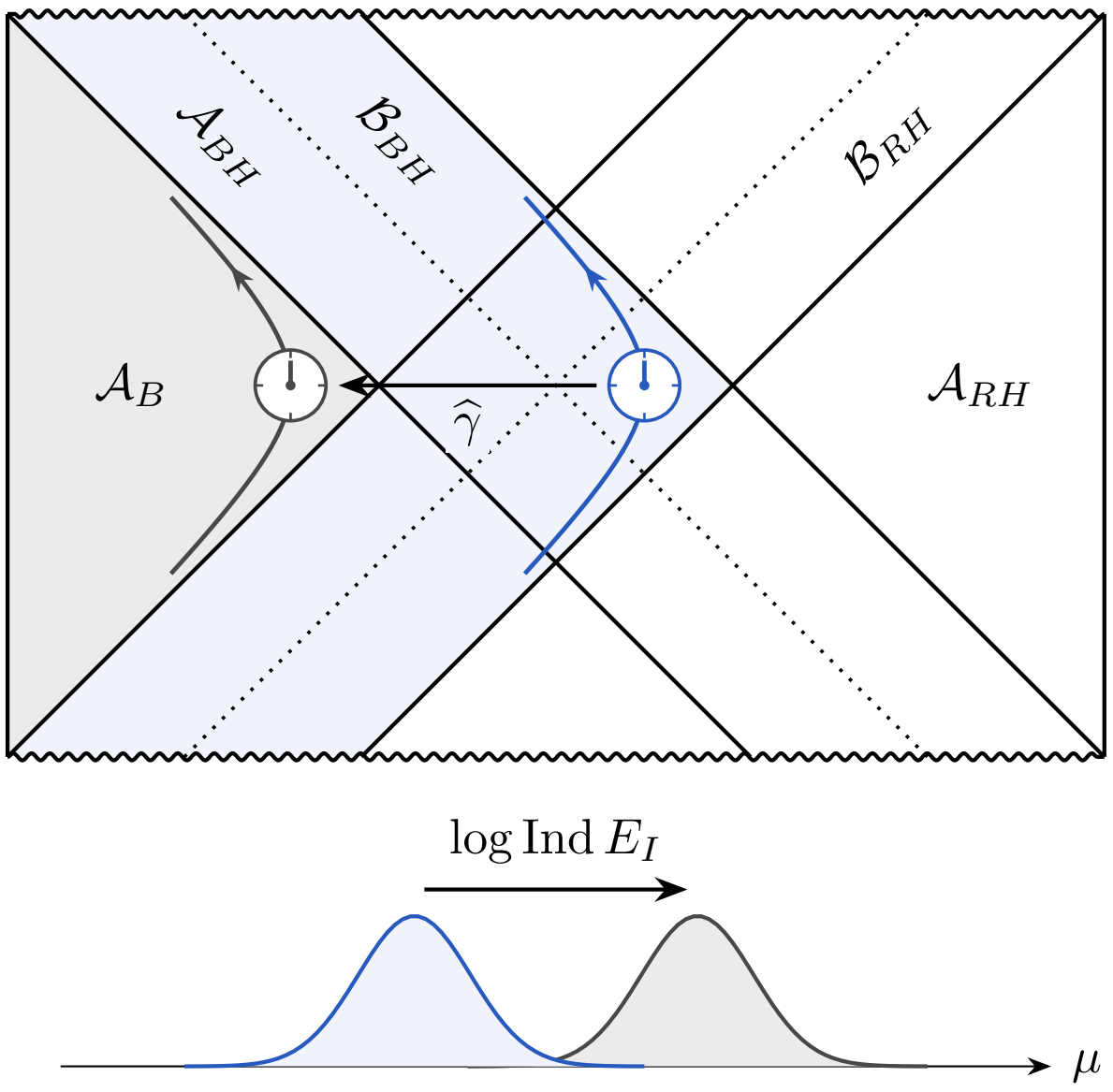

In order to compare entropies on different type II algebras, one needs to fix the relative normalization of their traces. In our setting, there are two natural choices for the normalization of the trace on the image of the lifted canonical endomorphism:
\begin{itemize}
\item The \textit{inclusion normalization}, where the trace $\tau_I$ on the subalgebra is obtained by restricting the trace on the larger algebra.
\item The \textit{transported normalization}, where the trace is transported along the canonical endomorphism,
\begin{equation} \label{eq:transported}
\tau_T\equiv \tau\circ\widehat{\gamma}^{-1}~.
\end{equation}
\end{itemize}
The latter normalization is natural from the point of view of the information recovery protocol, since it describes the algebra after the shift in the same way as before the shift. As we have shown, the lifted canonical endomorphism rescales the trace by the index of the conditional expectation, see figure \ref{fig:crossed-product-shift}. The two normalizations are therefore related by
\begin{equation}
\tau_{T}
=
(\mathrm{Ind}\,E)^{-1}\,\tau_{I}~,
\end{equation}
such that for any state $\hat \phi_B$ on the image $\widehat{\mathcal A}_B$ of the lifted canonical endomorphism, we have
\begin{equation}
S_{\tau_{T}}(\hat \phi_B)
=
S_{\tau_{I}}(\hat \phi_B)
-
\log\mathrm{Ind}\,E~.
\end{equation}
Had we adopted the inclusion normalization for the crossed product algebras associated with the inclusion $\mathcal A_B\subset \mathcal{B}_{BH}$, the corresponding entropy difference would always be non-negative. For example, this leads to the monotonicity statement for the entropic quantity studied in \cite{Sahu:2025upe, Sahu:2026xyt,Sahu:2026rwk}. On the other hand, $\Delta S$ takes into account the rescaling of the trace under the canonical shift.

A related scenario involving the generalized second law for black holes in terms of half-sided modular inclusions was considered in \cite{Faulkner:2024gst}. The difference between the two prescriptions can be understood from the physical situations that we wish to describe.\footnote{An important difference between the algebra inclusions considered in this paper and the half-sided modular inclusions considered in \cite{Faulkner:2024gst} is the existence of a conditional expectation. For nontrivial half-sided modular inclusions of the kind considered in \cite{Faulkner:2024gst}, the authors make use of an operator-valued weight which shares many properties with a conditional expectation, but also exhibits some important differences.} 
Whereas in the derivation of the generalized second law in \cite{Faulkner:2024gst} the asymptotic charge $\hat{h}$ is identified across different cuts of the horizon, in our proposed description of the Hawking process it seems more natural to have this operator change under the canonical endomorphism. We interpret the corresponding rescaling of the trace as accounting for the decrease in the area of the black hole as it loses energy. It is precisely this negative, state-independent contribution, which is absent when using the inclusion normalization, that allows $\Delta S$ to become negative after the Page time. 

Relatedly, the finite-index assumption raises some questions regarding the spacetime interpretation of the algebra inclusions considered in this paper. In particular, inclusions of algebras associated with nested spacetime regions in QFT generally do not admit conditional expectations of finite index. It would therefore be interesting to understand how the inclusions considered here can arise from an underlying spacetime picture. 

As a first step, we note that some of the algebraic constructions introduced in this paper do not require the existence of a conditional expectation, but can be formulated more generally in terms of a faithful normal semifinite operator-valued weight \cite{HAAGERUP1979175, Nill:1994be} 
\beq 
T_I:\mathcal{A}_{BH}\to\mathcal{A}_B~.
\eeq
In particular, both the inclusion of crossed product algebras, \beq 
\mathcal{A}_B\rtimes_{\omega_B}\mathbb{R}
\subset
\mathcal{A}_{BH}\rtimes_{\omega_B\circ T_I}\mathbb{R}~,
\eeq
and the construction of the lifted canonical endomorphism $\widehat{\gamma}$ can be generalized to this setting. The action of the latter on the modular generator is then given by
\begin{equation}
  \widehat{\gamma}(e^{is\hat h_{\psi_{BH}}})=\left(\frac{d(\omega_B\circ T_I\circ T_H)}{d\psi_{BH}}\right)^{is}e^{is\hat h_{\psi_{BH}}}~,
\end{equation}
where $\omega_B\circ T_I\circ T_H$ is no longer a finite weight. In contrast to the finite-index case, this weight cannot be written as a normalized state multiplied by a finite constant, and we can therefore no longer separate the change in the modular generator into a change of reference state and a state-independent rescaling. The action on the dressed type III$_1$ algebra remains of the form 
\beq 
\widehat{\gamma}(\Delta_{\psi_{BH}}^{-i\hat{t}}b\Delta_{\psi_{BH}}^{i\hat{t}}) = \Delta_{\psi_{BH}}^{-i\hat{t}}\gamma (b)\Delta_{\psi_{BH}}^{i\hat{t}}~, \quad \mathrm{where} \quad \gamma (b)=J_{\omega_{BH}}J_{\psi_{BH}}b J_{\psi_{BH}}J_{\omega_{BH}}~.
\eeq
Interestingly, for certain nested spacetime regions in QFT the canonical endomorphism $\gamma$ has a clear geometric interpretation as a {\it spacetime translation} \cite{wiesbrock1993halfsided, vanderHeijden:2024tdk}. The corresponding algebra inclusion, however, does not admit a conditional expectation. In contrast, for finite index inclusions which lead to a finite change in entropy, the canonical endomorphism no longer admits an exact geometric interpretation.

A similar distinction arises when considering the action of the lifted canonical endomorphism on the trace. In the infinite index case, the ambient trace does not restrict to a semifinite trace on $\widehat{\mathcal{A}}_B$. While the transported trace \eqref{eq:transported} still exists, there is no longer an inclusion normalization to which it can be related by a finite rescaling. Consequently, the prescription for fixing the relative normalization of the traces used in our derivation of $\Delta S$ does not generalize to inclusions of infinite index. Furthermore, in the absence of a Pimsner--Popa inequality with a strictly positive constant, we lose the upper bound on the relative entropy that was essential in deriving the two-sided bounds on $\Delta S$. It would be interesting to understand whether additional physical input, beyond the algebraic data of the inclusion, could provide a prescription for comparing the entropies in the infinite index setting.

\section*{Acknowledgements}
We would like to thank Misha Isachenkov, Bahman Najian, Antony Speranza and Herman Verlinde for useful discussions. 
JT, PvdH and EV are supported by the Spinoza grant and the Delta ITP consortium, both of which are programs of the Netherlands Organisation for Scientific Research (NWO) which is funded by the Dutch Ministry of Education, Culture and Science (OCW). JvdH is supported in part by the Natural Sciences and Engineering Research Council of Canada (NSERC) and the Simons Foundation via a Simons Investigator Award. AI tools (ChatGPT 6 and Claude) were only used in the final stage of the project to proofread the draft and improve the figures.

\appendix

\section{Mathematical background}
\label{app:A}

This appendix is a collection of some technical definitions and results from the theory of von Neumann algebras that are used in the main text. We start with states and weights in appendix~\ref{app:weights}, then modular theory, including relative modular operators, relative entropy and Connes cocycles in appendix~\ref{sec:modulartheory}. We introduce spatial derivatives and the notation built on them in appendix~\ref{app:spatial} and then discuss operator-valued weights, conditional expectations and the Jones--Kosaki index in appendix~\ref{sec:appendixB}. Finally we discuss the trace on the modular crossed product in appendix~\ref{app:crossedtrace}.

Throughout this appendix, $\mathcal{A}\subset\mathcal{B}(\mathcal{H})$ is a von Neumann algebra with commutant $\mathcal{A}'$, and $\mathcal{A}_+$ denotes its positive cone, i.e.\ the set of operators of the form $a^\dagger a$ with $a\in\mathcal{A}$. We use lower-case Greek letters ($\phi,\psi,\omega,\dots$) for states (and weights), i.e.\ functionals on the algebra, and upper-case Greek letters ($|\Phi\rangle,|\Psi\rangle,|\Omega\rangle, \dots$) for vectors in $\mathcal{H}$ that represent them. To build intuition we repeatedly use the type I case, in which $\mathcal{H}=\mathcal{H}_{\mathcal{A}}\otimes\mathcal{H}_{\mathcal{A}'}$, $\mathcal{A}=\mathcal{B}(\mathcal{H}_{\mathcal{A}})\otimes 1$, and every state is described by a density matrix.

\subsection{States and weights}
\label{app:weights}

From the operator-algebraic point of view, a state is a way to assign expectation values to observables. States are a special case of the more general notion of a weight, which may take infinite values and is needed, for instance, to describe traces on infinite algebras:

\begin{definition}[Weight]
A \emph{weight} on $\mathcal{A}$ is a map $\phi:\mathcal{A}_+\to[0,\infty]$ that is additive and positively homogeneous,
\beq
\phi(a+b)=\phi(a)+\phi(b)~, \qquad \phi(\lambda a)=\lambda\,\phi(a)~, \qquad a,b\in\mathcal{A}_+~,\ \lambda\geq 0~.
\eeq

\end{definition}

We introduce some further properties that are usually imposed. A weight is called
\begin{itemize}
\item \emph{faithful} if $\phi(a)=0$ for $a\in\mathcal{A}_+$ implies $a=0$;
\item \emph{normal} if $\phi(\sup_i a_i)=\sup_i\phi(a_i)$ for every bounded increasing sequence $(a_i)$ in $\mathcal{A}_+$;
\item \emph{semifinite} if the set $\{a\in\mathcal{A}_+:\phi(a)<\infty\}$ generates $\mathcal{A}$ as a von Neumann algebra.
\end{itemize}
Unless stated otherwise, all weights in this paper are faithful, normal and semifinite. A weight that is finite on all of $\mathcal{A}_+$ extends by linearity to a positive linear functional on $\mathcal{A}$. A normal positive linear functional is an element of the \emph{predual} $\mathcal{A}_*$ of $\mathcal{A}$, the space of $\sigma$-weakly continuous\footnote{The $\sigma$-weak topology on $B(\mathcal{H})$ is the topology in which a net $a_i$ converges to $a$ if $\tau_{\mathcal{H}}(\rho\,a_i)\to\tau_{\mathcal{H}}(\rho\,a)$ for every trace-class operator $\rho$, i.e.\ if all expectation values in all (mixed) states converge. A linear functional on $\mathcal{A}$ is $\sigma$-weakly continuous if and only if it is of the form $\omega(a)=\tau_{\mathcal{H}}(\rho\,a)$ for some trace-class operator $\rho$.} linear functionals.

\begin{definition}[State]
A \emph{state} is a weight with $\phi(1)=1$, i.e.\ a normalized linear functional on the algebra.
\end{definition}

Every unit vector $|\Phi\rangle\in\mathcal{H}$ defines a normal state 
\beq
\phi(a)=\langle\Phi|a|\Phi\rangle~,
\eeq 
on $\mathcal{A}$. Conversely, in the standard representation used throughout this paper, every normal state is of this form. 
%In the type I case, $\phi(a)=\tau(\rho_\phi\,a)$ with $\rho_\phi$ the reduced density matrix of $|\Phi\rangle$.

\begin{definition}[Trace]
A weight $\tau$ is a \emph{trace} if $\tau(a^\dagger a)=\tau(a a^\dagger)$ for all $a\in\mathcal{A}$.
\end{definition}

On its domain of definition a trace satisfies $\tau(ab)=\tau(ba)$. A von Neumann algebra admits a faithful normal semifinite trace if and only if it is semifinite, i.e.\ of type I or II. On a type II$_\infty$ factor such a trace exists and is unique up to multiplication by a positive constant, but $\tau(1)=\infty$, so it is a weight and not a state. Type III algebras admit no such trace. Given a trace $\tau$, a normal state $\omega$ is described by a density matrix $\rho_\omega$ affiliated with $\mathcal{A}$, defined by $\omega(a)=\tau(\rho_\omega a)$, and its entropy is \beq 
S_\tau(\omega)\equiv -\tau(\rho_\omega\log\rho_\omega)~.
\eeq
Rescaling $\tau\to c\,\tau$ shifts all entropies by
\beq 
S_{\tau}(\omega) \to S_{\tau}(\omega) + \log c~.
\eeq

\subsection{Modular theory}
\label{sec:modulartheory}

We summarize the relevant results of Tomita--Takesaki theory; see \cite{Witten_2018,takesaki2003theory2} for reviews.

\subsubsection{Modular operator and modular conjugation} Let $|\Phi\rangle\in\mathcal{H}$ be cyclic and separating for $\mathcal{A}$, and let $\phi$ be the corresponding state. The \emph{Tomita operator} $S_\phi$ is the closure of the antilinear operator defined by
\beq
S_\phi\,a|\Phi\rangle=a^\dagger|\Phi\rangle~, \qquad a\in\mathcal{A}~.
\eeq
It has a unique polar decomposition
\beq
S_\phi=J_\phi\,\Delta_\phi^{1/2}~, \qquad \Delta_\phi\equiv S_\phi^\dagger S_\phi~,
\eeq
where the \emph{modular operator} $\Delta_\phi$ is positive and self-adjoint, and the \emph{modular conjugation} $J_\phi$ is antiunitary with $J_\phi^2=1$. These satisfy
\beq
J_\phi\Delta_\phi J_\phi=\Delta_\phi^{-1}~, \qquad J_\phi\Delta_\phi^{it}J_\phi=\Delta_\phi^{it}~, \qquad \Delta_\phi|\Phi\rangle=J_\phi|\Phi\rangle=|\Phi\rangle~.
\eeq
The second relation follows from the first because $J_\phi$ is antilinear. For the commutant, the same vector gives $J'_\phi=J_\phi$ and $\Delta'_\phi=\Delta_\phi^{-1}$. In the type I case,
\beq \label{finitemodularflow}
\Delta_\phi=\rho_\phi\otimes\rho_{\phi'}^{-1}~,
\eeq
where $\rho_\phi$ and $\rho_{\phi'}$ are the reduced density matrices of $|\Phi\rangle$ on $\mathcal{A}$ and $\mathcal{A}'$.

\subsubsection{Tomita's theorem and the modular flow} The central result of modular theory is that
\beq
J_\phi\,\mathcal{A}\,J_\phi=\mathcal{A}'~, \qquad \Delta_\phi^{it}\,\mathcal{A}\,\Delta_\phi^{-it}=\mathcal{A}~, \qquad t\in\mathbb{R}~.
\eeq
The \emph{modular flow} of $\phi$ is the one-parameter group of automorphisms
\beq \label{eq:app-modflow}
\sigma^\phi_t(a)\equiv\Delta_\phi^{it}\,a\,\Delta_\phi^{-it}~, \qquad a\in\mathcal{A}~,
\eeq
which in the type I case reduces to $\sigma^\phi_t(a)=\rho_\phi^{it}a\rho_\phi^{-it}$. The modular flow depends only on the state $\phi$, not on the vector representing it, and the construction extends to faithful normal semifinite weights. The state is invariant, $\phi\circ\sigma^\phi_t=\phi$, and satisfies the \emph{KMS condition}: for $a,b\in\mathcal{A}$, the function $t\mapsto\phi(a\,\sigma^\phi_t(b))$ extends analytically to the strip $-1\leq\mathrm{Im}\,t\leq0$, with
\beq \label{eq:KMS}
\phi\big(a\,\sigma^\phi_{-i}(b)\big)=\phi(ba)~.
\eeq
In the type I case this is the identity $\tau(\rho_\phi\,a\,\rho_\phi\,b\,\rho_\phi^{-1})=\tau(\rho_\phi\,b\,a)$. The modular flow is inner, i.e.\ implemented by unitaries in $\mathcal{A}$, if and only if $\mathcal{A}$ is semifinite. For type III algebras it is outer. It is convenient to introduce the \emph{modular Hamiltonian} 
\beq 
H_\phi\equiv-\log\Delta_\phi~.
\eeq
In the type I case, $H_\phi=H_\phi^L\otimes1-1\otimes H_\phi^R$ with $H^L_\phi=-\log\rho_\phi$ and $H^R_\phi=-\log\rho_{\phi'}$, so that the modular flow is time evolution with respect to $H_\phi$. 

\subsubsection{Relative modular operator} Let $\omega$ be a normal state, represented by $|\Omega\rangle$. The \emph{relative Tomita operator} is the closure of
\beq
S_{\omega|\phi}\,a|\Phi\rangle=a^\dagger|\Omega\rangle~, \qquad a\in\mathcal{A}~,
\eeq
with polar decomposition $S_{\omega|\phi}=J_{\omega|\phi}\Delta_{\omega|\phi}^{1/2}$. The \emph{relative modular operator} $\Delta_{\omega|\phi}$ reduces to $\Delta_\phi$ for $\omega=\phi$, and in the type I case
\beq
\Delta_{\omega|\phi}=\rho_\omega\otimes\rho_{\phi'}^{-1}~.
\eeq
Thus the relative modular operator acts on $\mathcal{A}$ as the modular flow of $\omega$ and on $\mathcal{A}'$ as the modular flow of $\phi$ run backwards:
\beq
\Delta_{\omega|\phi}^{it}\,a\,\Delta_{\omega|\phi}^{-it}=\sigma^\omega_t(a)~, \qquad \Delta_{\omega|\phi}^{it}\,a'\,\Delta_{\omega|\phi}^{-it}=\Delta_{\phi}^{it}\,a'\,\Delta_{\phi}^{-it}~.
\eeq

The relative entropy of $\phi$ with respect to $\omega$ is defined by \cite{araki1977relative}
\beq \label{relativeent}
S_{\mathrm{rel}}(\phi\,\|\,\omega)\equiv-\langle\Phi|\log\Delta_{\omega|\phi}|\Phi\rangle~.
\eeq
The following properties are used in the main text:
\begin{itemize}
\item \emph{Positivity}: for states, $S_{\mathrm{rel}}(\phi\|\omega)\geq0$, with equality if and only if $\phi=\omega$.
\item \emph{Monotonicity}: $S_{\mathrm{rel}}(\phi\circ\Lambda\|\omega\circ\Lambda)\leq S_{\mathrm{rel}}(\phi\|\omega)$ for every normal unital completely positive map $\Lambda$. In particular, restricting both states to a subalgebra $\mathcal{N}\subset\mathcal{A}$ cannot increase the relative entropy, $S_{\mathrm{rel}}(\phi|_{\mathcal{N}}\|\omega|_{\mathcal{N}})\leq S_{\mathrm{rel}}(\phi\|\omega)$.
\item If $\omega_1\leq\omega_2$, then $S_{\mathrm{rel}}(\phi\|\omega_2)\leq S_{\mathrm{rel}}(\phi\|\omega_1)$.
\item \emph{Scaling}: $S_{\mathrm{rel}}(\phi\|c\,\omega)=S_{\mathrm{rel}}(\phi\|\omega)-\log c$ for $c>0$.
\end{itemize}
When $\mathcal{A}$ is semifinite with trace $\tau$, one has $S_{\mathrm{rel}}(\phi\|\omega)=\tau(\rho_\phi\log\rho_\phi-\rho_\phi\log\rho_\omega)$ in terms of the density matrices relative to $\tau$.

\subsubsection{Connes cocycle} Although $\Delta_\phi$ and $\Delta_{\omega|\phi}$ are not elements of $\mathcal{A}$, the combination
\beq \label{eq:app-cocycle}
u_{\omega|\phi}(t)\equiv(D\omega:D\phi)_t=\Delta_{\omega|\phi}^{it}\,\Delta_\phi^{-it}=\Delta_\omega^{it}\,\Delta_{\phi|\omega}^{-it}~,
\eeq
is a unitary element of $\mathcal{A}$, the \emph{Connes cocycle} \cite{ASENS_1973_4_6_2_133_0}. In the type I case this is immediate:
\beq
u_{\omega|\phi}(t)=\big(\rho_\omega^{it}\otimes\rho_{\phi'}^{-it}\big)\big(\rho_\phi^{-it}\otimes\rho_{\phi'}^{it}\big)=\rho_\omega^{it}\rho_\phi^{-it}\otimes1~.
\eeq
The Connes cocycle has the following properties:
\begin{align}
&u_{\omega|\phi}(t)\,\sigma^{\phi}_t(a)\,u_{\omega|\phi}(t)^{\dagger}=\sigma^{\omega}_t(a)~, &&\text{(intertwining)} \nonumber\\
&u_{\omega|\phi}(s+t)=u_{\omega|\phi}(s)\,\sigma^\phi_s\big(u_{\omega|\phi}(t)\big)~, &&\text{(cocycle identity)}\nonumber\\
&u_{\omega|\phi}(t)\,u_{\phi|\chi}(t)=u_{\omega|\chi}(t)~, &&\text{(chain rule)} \label{eq:app-cocycleprops}\\
&u_{c\,\omega|\phi}(t)=c^{it}\,u_{\omega|\phi}(t)~, \quad c>0~, &&\text{(scaling)}\nonumber\\
&\phi\big(a\,u_{\omega|\phi}(-i)\big)=\omega(a)~. &&\text{(analytic continuation)}\nonumber
\end{align}
The last property holds for $a$ in a suitable dense domain, and in the type I case reads $u_{\omega|\phi}(-i)=\rho_\omega\rho_\phi^{-1}$. Conversely, by Connes' Radon--Nikodym theorem, every family of unitaries in $\mathcal{A}$ satisfying the cocycle identity and an appropriate KMS-type condition is the cocycle of a unique weight. The generator
\beq \label{eq:app-relham}
H_{\omega|\phi}\equiv-i\,\frac{d}{dt}\,u_{\omega|\phi}(t)\Big|_{t=0}~,
\eeq
is the \emph{relative modular Hamiltonian}; in the type I case it equals $\log\rho_\omega-\log\rho_\phi$. Unlike $\log\Delta_\phi$, it is affiliated with $\mathcal{A}$, i.e.\ it is a one-sided operator. Its expectation value gives the relative entropy: 
\beq 
S_{\mathrm{rel}}(\phi\|\omega)=-\phi\big(H_{\omega|\phi}\big)~.
\eeq

\subsection{Spatial derivative notation}
\label{app:spatial}

The modular operator involves two weights: one on $\mathcal{A}$ and one on its commutant. Connes' spatial derivative notation makes this explicit \cite{CONNES1980153,Hollands:2020owv}:

\begin{definition} [Bounded vector] Let $\phi$ be a weight on $\mathcal{A}$ and $\psi'$ a weight on $\mathcal{A}'$. Let $\mathcal{H}_{\psi'}$ be the GNS Hilbert space of $\psi'$, with $\Lambda_{\psi'}(a')$ the vector associated with $a'\in\mathcal{A}'$. A vector $|\xi\rangle\in\mathcal{H}$ is called $\psi'$-bounded if the map
\beq
R^{\psi'}(\xi):\mathcal{H}_{\psi'}\to\mathcal{H}~, \qquad R^{\psi'}(\xi)\Lambda_{\psi'}(a')=a'|\xi\rangle~,
\eeq
extends to a bounded operator. Since $R^{\psi'}(\xi)$ intertwines the actions of $\mathcal{A}'$, the operator $R^{\psi'}(\xi)R^{\psi'}(\xi)^\dagger$ belongs to $\mathcal{A}_+$.
\end{definition}

\begin{definition}[Spatial derivative]
The \emph{spatial derivative} $d\phi/d\psi'$ is the unique positive self-adjoint operator on $\mathcal{H}$ whose quadratic form is
\beq \label{eq:spatial-derivative-R}
\left\langle\xi\,\Big|\,\frac{d\phi}{d\psi'}\,\Big|\,\xi\right\rangle=\phi\Big(R^{\psi'}(\xi)\,R^{\psi'}(\xi)^\dagger\Big)~,
\eeq
on the $\psi'$-bounded vectors.
\end{definition}

In the type I case, we have $d\phi/d\psi'=\rho_\phi\otimes\rho_{\psi'}^{-1}$. Equivalently, using the Kosaki relation for the operator-valued weight $\phi^{-1}$ from appendix~\ref{sec:appendixB}, $\psi'\circ\phi^{-1}$ is a weight on $B(\mathcal{H})$ whose density with respect to the ordinary trace on $\mathcal{H}$ is the inverse spatial derivative:
\beq \label{eq:spatial-derivative-ovw}
(\psi'\circ\phi^{-1})(x)=\tau_{\mathcal{H}}\!\left(\frac{d\psi'}{d\phi}\,x\right)~, \qquad x\in B(\mathcal{H})_+~.
\eeq
In the type I case, the density matrix associated to $\psi'\circ\phi^{-1}$ is indeed given by $(\rho_\phi\otimes\rho_{\psi'}^{-1})^{-1}$.

\paragraph{Basic properties.} The following properties are used throughout the main text:
\begin{enumerate}
\item \emph{Inversion}: exchanging the roles of the algebra and its commutant inverts the spatial derivative,
\beq \label{eq:spatial-derivative-inverse}
\frac{d\psi'}{d\phi}=\left(\frac{d\phi}{d\psi'}\right)^{-1}~.
\eeq
\item \emph{Modular action}: the unitary group of the spatial derivative implements the modular flow of $\phi$ on $\mathcal{A}$ and the backward modular flow of $\psi'$ on $\mathcal{A}'$,
\beq
\left(\frac{d\phi}{d\psi'}\right)^{it}a\left(\frac{d\phi}{d\psi'}\right)^{-it}=\sigma^\phi_t(a)~, \qquad \left(\frac{d\phi}{d\psi'}\right)^{it}a'\left(\frac{d\phi}{d\psi'}\right)^{-it}=\sigma^{\psi'}_{-t}(a')~.
\eeq
\item \emph{Scaling}: $d(c\,\phi)/d\psi'=c\,d\phi/d\psi'$ and $d\phi/d(c\,\psi')=c^{-1}d\phi/d\psi'$ for $c>0$.
\item \emph{Antiunitary conjugation}: for an antiunitary $J$, define the weights $\omega^J(x)\equiv\omega(Jx^\dagger J)$ on $J\mathcal{A}J$ and similarly $\sigma'^J$ on $J\mathcal{A}'J$. Then $J\,(d\omega/d\sigma')\,J=d\omega^J/d\sigma'^J$, and hence, by inversion and antilinearity,
\beq \label{eq:spatial-J}
J\left(\frac{d\omega}{d\sigma'}\right)^{is}J=\left(\frac{d\sigma'^J}{d\omega^J}\right)^{is}~.
\eeq
\end{enumerate}

Let $\psi$ be a faithful normal state on $\mathcal{A}$ with vector representative $|\Psi\rangle$, and let $\psi'(a')\equiv\langle\Psi|a'|\Psi\rangle=\psi(J_\psi a'^\dagger J_\psi)$ be the associated commutant state. Then
\begin{align}
\Delta_{\phi|\psi}=\frac{d\phi}{d\psi'}~, \quad 
\Delta_\psi=\frac{d\psi}{d\psi'}~, \quad 
\Delta_\psi^{-1}=\frac{d\psi'}{d\psi}~. \label{eq:inverse-modular-spatial}
\end{align}
This is consistent with the type I expressions $\Delta_{\phi|\psi}=\rho_\phi\otimes\rho_{\psi'}^{-1}$ and $\Delta_\psi=\rho_\psi\otimes\rho_{\psi'}^{-1}$. Using \eqref{eq:inverse-modular-spatial}, the Connes cocycle \eqref{eq:app-cocycle} can be written as
\beq \label{eq:cocycle-spatial}
(D\phi:D\psi)_t=\left(\frac{d\phi}{d\psi'}\right)^{it}\left(\frac{d\psi}{d\psi'}\right)^{-it}=\left(\frac{d\phi}{d\psi'}\right)^{it}\left(\frac{d\psi'}{d\psi}\right)^{it}~.
\eeq
More generally, the commutant weight can be replaced by any faithful normal semifinite reference weight $\chi'$ on $\mathcal{A}'$, and the result is independent of this choice:
\beq \label{eq:cocycle-spatial-reference}
(D\phi:D\psi)_t=\left(\frac{d\phi}{d\chi'}\right)^{it}\left(\frac{d\psi}{d\chi'}\right)^{-it}~.
\eeq
This is the noncommutative analogue of expressing a Radon--Nikodym derivative through an arbitrary common reference measure. With a common reference weight the chain rule becomes manifest, because the middle factors are adjacent inverse powers of the same operator:
\beq \label{eq:connes-chain-rule}
(D\phi:D\psi)_t\,(D\psi:D\omega)_t=\left(\frac{d\phi}{d\chi'}\right)^{it}\left(\frac{d\psi}{d\chi'}\right)^{-it}\left(\frac{d\psi}{d\chi'}\right)^{it}\left(\frac{d\omega}{d\chi'}\right)^{-it}=(D\phi:D\omega)_t~.
\eeq

Motivated by \eqref{eq:cocycle-spatial}, for two weights $\omega,\phi$ on the same algebra we write
\beq \label{eq:spatialderivs}
\left(\frac{d\omega}{d\phi}\right)^{it}\equiv(D\omega:D\phi)_t=u_{\omega|\phi}(t)~, \qquad \log\left(\frac{d\omega}{d\phi}\right)\equiv-i\,\frac{d}{dt}\,u_{\omega|\phi}(t)\Big|_{t=0}~.
\eeq
In the type I case, $(d\omega/d\phi)^{it}=\rho_\omega^{it}\rho_\phi^{-it}$ and $\log(d\omega/d\phi)=\log\rho_\omega-\log\rho_\phi$. With this notation, products of imaginary powers obey the following rules, all of which follow from \eqref{eq:cocycle-spatial} and \eqref{eq:cocycle-spatial-reference}:
\begin{align}
\left(\frac{d\phi}{d\chi'}\right)^{it}\left(\frac{d\chi'}{d\psi}\right)^{it}&=\left(\frac{d\phi}{d\psi}\right)^{it}~, \qquad
\left(\frac{d\phi}{d\psi}\right)^{it}\left(\frac{d\psi}{d\chi'}\right)^{it}=\left(\frac{d\phi}{d\chi'}\right)^{it}~, \nonumber\\
\left(\frac{d\phi}{d\psi}\right)^{it}\left(\frac{d\psi}{d\omega}\right)^{it}&=\left(\frac{d\phi}{d\omega}\right)^{it}~, \qquad
\left(\frac{d(c\,\phi)}{d\psi}\right)^{it}=c^{it}\left(\frac{d\phi}{d\psi}\right)^{it}~. \label{eq:app-cancellation}
\end{align}
Since the operators involved do not commute in general, products in the opposite order cannot be simplified; for example, $(d\chi'/d\phi)^{it}(d\psi/d\chi')^{it}\neq(d\psi/d\phi)^{it}$.

\subsection{Operator-valued weights, conditional expectations and the index}
\label{sec:appendixB}

Let $\mathcal{N}\subset\mathcal{A}$ be an inclusion of von Neumann algebras. An operator-valued weight generalizes a weight by taking values in $\mathcal{N}$ rather than in $[0,\infty]$, and may be unbounded. Its values lie in the so-called extended positive part of $\mathcal{N}$:

\begin{definition}[Extended positive part]
The \emph{extended positive part} $\widehat{\mathcal{N}}_+$ of $\mathcal{N}$ is the set of maps $m:\mathcal{N}_{*}^+\to[0,\infty]$ on the positive normal functionals that are additive, positively homogeneous and lower semicontinuous.
\end{definition}

Every $n\in\mathcal{N}_+$ defines an element $m(\omega)=\omega(n)$ of $\widehat{\mathcal{N}}_+$. More generally, $\widehat{\mathcal{N}}_+$ contains all positive self-adjoint operators affiliated with $\mathcal{N}$, possibly densely defined only on a closed subspace, as well as the element $+\infty$. We then have the following definition:

\begin{definition}[Operator-valued weight \cite{HAAGERUP1979175}]
An \emph{operator-valued weight} from $\mathcal{A}$ to $\mathcal{N}$ is a map $T:\mathcal{A}_+\to\widehat{\mathcal{N}}_+$ that is additive, positively homogeneous, and satisfies the bimodule property\footnote{Products $n^\dagger m\,n$ with $n\in\mathcal{N}$ are defined by $(n^\dagger m\,n)(\omega)=m(n\,\omega\,n^\dagger)$, where $(n\,\omega\,n^\dagger)(x)=\omega(n^\dagger x\,n)$.}
\beq \label{eq:operator-valued-weight-bimodule}
T(n^\dagger a\,n)=n^\dagger\,T(a)\,n~, \qquad a\in\mathcal{A}_+~,\ n\in\mathcal{N}~.
\eeq
\end{definition}

Faithfulness, normality and semifiniteness are defined as for weights, and we always assume these properties. We denote the set of such operator-valued weights by $P(\mathcal{A},\mathcal{N})$. On the elements where it is finite, $T$ extends to a linear map satisfying $T(n_1a\,n_2)=n_1T(a)n_2$ for $n_1,n_2\in\mathcal{N}$. Two basic examples are the following:
\begin{itemize}
\item A weight $\phi$ on $\mathcal{A}$ is an operator-valued weight onto the scalars, $\phi\in P(\mathcal{A},\mathbb{C})$.
\item For a weight $\phi$ on $\mathcal{N}$ and $T\in P(\mathcal{A},\mathcal{N})$, the composition $\phi\circ T$ is a weight on $\mathcal{A}$, the \emph{extension} of $\phi$ by $T$.
\end{itemize}
Another standard example is the partial trace: for $\mathcal{A}=\mathcal{N}\otimes M_d(\mathbb{C})$ and $\mathcal{N}\cong\mathcal{N}\otimes1$, the map \beq 
T=\mathrm{id}\otimes \text{Tr}~,
\eeq
is an operator-valued weight with $T(1)=d$. For $\mathcal{A}=\mathcal{N}\otimes B(\mathcal{K})$ with $\dim\mathcal{K}=\infty$, the map $\mathrm{id}\otimes \text{Tr}$ is an operator-valued weight with $T(1)=\infty$.

We now consider the notion of a \emph{conditional expectation} which can be viewed as a bounded and
normalized operator-valued weight, i.e., the non-commutative analogue of a normalized partial trace:

\begin{definition}[Conditional expectation]
A \emph{conditional expectation} from $\mathcal{A}$ onto $\mathcal{N}$ is a positive linear map $E:\mathcal{A}\to\mathcal{N}$ with $E(1)=1$ that satisfies the bimodule property
\beq \label{eq:conditional-expectation-bimodule}
E(n_1\,a\,n_2)=n_1\,E(a)\,n_2~, \qquad n_1,n_2\in\mathcal{N}~,\ a\in\mathcal{A}~.
\eeq
\end{definition}

In particular $E(n)=n$ for $n\in\mathcal{N}$, so $E$ is a projection of $\mathcal{A}$ onto $\mathcal{N}$. Conditional expectations are automatically completely positive, so a normal conditional expectation is a quantum channel with values in $\mathcal{N}$. We denote the set of faithful normal conditional expectations by $C(\mathcal{A},\mathcal{N})$. The standard example for $\mathcal{A}=\mathcal{N}\otimes M_d(\mathbb{C})$ is 
\beq 
E=\mathrm{id}\otimes\tau~,
\eeq
with $\tau=d^{-1}\text{Tr}$ the normalized trace.

Given a faithful normal state $\phi$ on $\mathcal{A}$, Takesaki's theorem states that a $\phi$-preserving conditional expectation onto $\mathcal{N}$ exists if and only if $\mathcal{N}$ is invariant under the modular flow of $\phi$ \cite{takesaki2003theory2,takesaki1972conditional}. The modular flow of an extended weight is related to that of the original weight as follows. Extending a weight with an operator-valued weight does not change its modular flow on the subalgebra, and cocycles between weights extended by the same $T$ are unchanged. For $T\in P(\mathcal{A},\mathcal{N})$ and a weight $\phi$ on $\mathcal{N}$ we have \cite{HAAGERUP1979175}
\beq \label{eq:app-extendedflow}
\sigma^{\phi\circ T}_t\big|_{\mathcal{N}}=\sigma^\phi_t~, \qquad T\circ\sigma^{\phi\circ T}_t=\sigma^\phi_t\circ T~, \qquad (D\phi_1\circ T:D\phi_2\circ T)_t=(D\phi_1:D\phi_2)_t~.
\eeq
In the partial trace example these are evident: $\rho_{\phi\circ T}=\rho_\phi\otimes1$, so that $\sigma^{\phi\circ T}_t=\sigma^\phi_t\otimes\mathrm{id}$.

Every faithful normal semifinite operator-valued weight determines a unique faithful normal semifinite operator-valued weight between the commutants, in the opposite direction \cite{HAAGERUP1979175,Kosaki1986Extension}:
\beq 
T\in P(\mathcal{A},\mathcal{N}) \qquad  \longrightarrow \qquad T^{-1}\in P(\mathcal{N}',\mathcal{A}')~.
\eeq
It is characterized by the \emph{Kosaki relation} between spatial derivatives (see appendix~\ref{app:spatial}),
\beq \label{eq:app-Kosaki}
\frac{d(\phi\circ T)}{d\psi'}=\frac{d\phi}{d(\psi'\circ T^{-1})}~,
\eeq
for all weights $\phi$ on $\mathcal{N}$ and $\psi'$ on $\mathcal{A}'$. The assignment of operator-valued weights $T\to T^{-1}$ satisfies
\beq
(T^{-1})^{-1}=T~, \qquad (T_1\circ T_2)^{-1}=T_2^{-1}\circ T_1^{-1}~.
\eeq
For a weight $\phi\in P(\mathcal{A},\mathbb{C})$, the dual $\phi^{-1}$ is an operator-valued weight from $\mathbb{C}'=B(\mathcal{H})$ to $\mathcal{A}'$.

\subsubsection{The Jones--Kosaki index} Given that a conditional expectation projects out certain degrees of freedom, it is useful to have a measure of how much information is removed. A crucial part of our discussion is the Jones--Kosaki index associated to a conditional expectation. 

The index was first introduced by Jones in the context of subfactors of type II$_1$ algebras, where it captures a notion of relative size between infinite-dimensional subalgebras. However, there is a more general definition due to Kosaki that extends to arbitrary von Neumann factors using the notion of operator-valued weights. Following Kosaki \cite{Kosaki1986Extension}, the index of $E\in C(\mathcal{A},\mathcal{N})$ is
\beq
\mathrm{Ind}\,E\equiv E^{-1}(1)~,
\eeq
with $\mathrm{Ind}\,E=\infty$ if $1$ is not in the domain of $E^{-1}$. For factors the index is a scalar in $[1,\infty]$.\footnote{By the bimodule property of $E^{-1}$ with respect to $\mathcal{A}'$, $E^{-1}(1)$ commutes with $\mathcal{A}'$, and it lies in (the extended positive part of) $\mathcal{A}'$. It is therefore affiliated with the center $\mathcal{A}\cap\mathcal{A}'$.} A conditional expectation onto $\mathcal{N}$ is in general not unique. When finite-index conditional expectations exist, there is a unique one with the smallest index, the \emph{minimal conditional expectation}, and its index is the \emph{minimal index}. For inclusions of type II$_1$ factors with the trace-preserving conditional expectation, the Kosaki index equals the Jones index. In the partial-trace example, $\mathrm{Ind}(\mathrm{id}\otimes\tau)=d^2$, which is minimal.

If $\mathrm{Ind}\,E<\infty$, normalizing $E^{-1}$ gives a conditional expectation between the commutants,
\beq \label{eq:commutcondexp}
E'\equiv(\mathrm{Ind}\,E)^{-1}\,E^{-1}\in C(\mathcal{N}',\mathcal{A}')~.
\eeq
Inserting this into \eqref{eq:app-Kosaki} and using $d\phi/d(c\,\psi')=c^{-1}\,d\phi/d\psi'$ gives the Kosaki relation in the normalized form
\beq \label{eq:app-Kosaki-normalized}
\frac{d(\phi\circ E)}{d\psi'}=(\mathrm{Ind}\,E)^{-1}\,\frac{d\phi}{d(\psi'\circ E')}~.
\eeq

A conditional expectation of finite index satisfies \cite{pimsner1986entropy,Kosaki1986Extension}
\beq \label{eq:app-PP}
a\ \leq\ (\mathrm{Ind}\,E)\,E(a)~, \qquad a\in\mathcal{A}_+~.
\eeq
Since $\mathrm{Ind}(E\otimes\mathrm{id}_n)=\mathrm{Ind}\,E$, the inequality also holds for all matrix amplifications. As a consequence, $\phi\circ E\geq(\mathrm{Ind}\,E)^{-1}\phi$ for every state $\phi$, and by properties of the relative entropy,
\beq \label{eq:app-PPrelent}
0 \ \leq \ S_{\mathrm{rel}}\big(\phi\,\big\|\,\phi\circ E\big)\ \leq\ \log\mathrm{Ind}\,E~.
\eeq
In the partial trace example, the bound is attained by a state that maximally entangles the $M_d(\mathbb{C})$ factor with $\mathcal{N}$.

\subsection{The trace on the modular crossed product}
\label{app:crossedtrace}

An element of the crossed product $\widehat{\mathcal{A}}=\mathcal{A}\rtimes_{\psi}\mathbb{R}$ can be written as
\beq
\tilde a=\int_{-\infty}^{\infty}ds\,\widehat{a(s)}\,\lambda(s)~, \qquad a(\mu)\equiv\int_{-\infty}^{\infty}ds\,e^{is\mu}\,a(s)~,
\eeq
with $\widehat{a}=\Delta_\psi^{-i\hat t}a\Delta_\psi^{i\hat t}$ and $\lambda(s)=e^{is\hat h}$. Here $a(\mu)$ is the Fourier component of $\tilde a$ at eigenvalue $\mu$ of $\hat h$. We assume that $s\mapsto a(s)$ extends analytically to the strip $-1\leq\mathrm{Im}\,s\leq0$, which holds on a dense set of elements.

\subsubsection{Dual weight and trace} The \emph{dual weight} of $\psi$ extends $\psi$ to the crossed product by integrating over the spectrum of $\hat h$:
\beq
\widetilde \psi(\tilde a)\equiv\int_{-\infty}^{\infty}d\mu\,\psi\big(a(\mu)\big)=2\pi\,\psi\big(a(0)\big)~,
\eeq
where $a(0)=a(s=0)$. The \emph{trace} is
\beq \label{eq:app-trace}
\tau(\tilde a)\equiv\int_{-\infty}^{\infty}d\mu\,e^{-\mu}\,\psi\big(a(\mu)\big)=2\pi\,\psi\big(a(-i)\big)~,
\eeq
where $a(-i)=a(s=-i)$ and the second form follows from $\int d\mu\,e^{(is-1)\mu}=2\pi\delta(s+i)$, understood by analytic continuation. Comparing the two expressions shows that $\tau=\widetilde\psi\big(e^{-\hat h/2}\,\cdot\,e^{-\hat h/2}\big)$, i.e.\ \beq 
\frac{d\widetilde\psi}{d\tau}=e^{\hat h}~.
\eeq

The product of two elements is $\tilde a\,\tilde b=\int du\,\widehat{c(u)}\lambda(u)$ with $c(u)=\int ds\,a(s)\,\sigma_s\big(b(u-s)\big)$. Hence
\beq
\tau(\tilde a\tilde b)=2\pi\int ds\,\psi\big(a(s)\,\sigma_s(b(-i-s))\big)~, \qquad
\tau(\tilde b\tilde a)=2\pi\int ds\,\psi\big(b(s)\,\sigma_s(a(-i-s))\big)~.
\eeq
In the second expression, shift the integration contour by substituting $s\to-i-s$, and use the invariance $\psi=\psi\circ\sigma_s$:
\beq
\tau(\tilde b\tilde a)=2\pi\int ds\,\psi\big(b(-i-s)\,\sigma_{-i-s}(a(s))\big)=2\pi\int ds\,\psi\big(\sigma_s(b(-i-s))\,\sigma_{-i}(a(s))\big)~.
\eeq
By the KMS condition \eqref{eq:KMS}, $\psi\big(y\,\sigma_{-i}(x)\big)=\psi(xy)$, the integrand equals 
\beq 
\psi\big(a(s)\,\sigma_s(b(-i-s))\big)~,
\eeq
and therefore $\tau(\tilde b\tilde a)=\tau(\tilde a\tilde b)$. The sign of the exponent in \eqref{eq:app-trace} is fixed by this argument: with $e^{+\mu}$ one would need $\psi(y\,\sigma_{i}(x))=\psi(xy)$, which is the KMS condition for the opposite sign convention of the modular flow.

\subsubsection{Uniqueness and normalization} For a type III$_1$ factor $\mathcal{A}$, the crossed product is a type II$_\infty$ factor, so its trace is unique up to a positive constant. The \emph{dual action} $\theta_p$, $p\in\mathbb{R}$, acts as $\theta_p(\widehat a)=\widehat a$ and $\theta_p(\lambda(s))=e^{ips}\lambda(s)$, which shifts $\hat h\to\hat h+p$. Under it the trace is rescaled,
\beq
\tau\circ\theta_p=e^{p}\,\tau~,
\eeq
since $a(\mu)\to a(\mu+p)$ in \eqref{eq:app-trace}. A rescaling of the trace is therefore equivalent to a constant shift of $\hat h$. The normalization in \eqref{eq:app-trace}, fixed by $d\widetilde\psi/d\tau=e^{\hat h}$, is the canonical trace. It does not depend on the choice of $\psi$: changing $\psi$ conjugates the crossed product by a unitary in the algebra and changes the dual weight accordingly. This canonical normalization is what makes the comparison of entropies between different crossed product algebras in the main text meaningful.

\bibliographystyle{JHEP}
\bibliography{references}

@article{Kosaki1986Extension,
  title={Extension of Jones' theory on index to arbitrary factors},
  author={Kosaki, Hideki},
  journal={Journal of Functional Analysis},
  volume={66},
  number={1},
  pages={123--140},
  year={1986},
  publisher={Elsevier}
}

@article{Casini:2019kex,
    author = "Casini, Horacio and Huerta, Marina and Mag{\'a}n, Javier M. and Pontello, Diego",
    title = "{Entanglement entropy and superselection sectors. Part I. Global symmetries}",
    eprint = "1905.10487",
    archivePrefix = "arXiv",
    primaryClass = "hep-th",
    doi = "10.1007/JHEP02(2020)014",
    journal = "JHEP",
    volume = "02",
    pages = "014",
    year = "2020"
}

@article{Xu2020,

    author  = {Xu, Feng},
    title   = {On Relative Entropy and Global Index},
    journal = {Transactions of the American Mathematical Society},
    volume  = {373},
    number  = {5},
    pages   = {3515--3539},
    year    = {2020},
    doi     = {}
}

@article{Magan:2020ake,
    author = "Magan, Javier M. and Pontello, Diego",
    title = "{Quantum Complementarity through Entropic Certainty Principles}",
    eprint = "2005.01760",
    archivePrefix = "arXiv",
    primaryClass = "hep-th",
    doi = "10.1103/PhysRevA.103.012211",
    journal = "Phys. Rev. A",
    volume = "103",
    number = "1",
    pages = "012211",
    year = "2021"
}

@article{Corbeel:2026xqb,
    author = "Corbeel, Aude and Tu, Jingxin and van den Heuvel, Pim and van der Heijden, Jeremy and Verlinde, Erik",
    title = "{Algebraic Complexity and Black Hole Complementarity}",
    eprint = "2609.19267",
    archivePrefix = "arXiv",
    primaryClass = "hep-th",
    month = "9",
    year = "2026"
}

@article{Leutheusser:2025zvp,
    author = "Leutheusser, Samuel and Liu, Hong",
    title = "{Volume as an index of a subalgebra}",
    eprint = "2508.00056",
    archivePrefix = "arXiv",
    primaryClass = "hep-th",
    month = "7",
    year = "2025"
}

@article{Kudler-Flam:2023qfl,
    author = "Kudler-Flam, Jonah and Leutheusser, Samuel and Satishchandran, Gautam",
    title = "{Generalized black hole entropy is von Neumann entropy}",
    eprint = "2309.15897",
    archivePrefix = "arXiv",
    primaryClass = "hep-th",
    doi = "10.1103/PhysRevD.111.025013",
    journal = "Phys. Rev. D",
    volume = "111",
    number = "2",
    pages = "025013",
    year = "2025"
}

@article{Sahu:2025upe,
    author = "Sahu, Abhisek and van der Heijden, Jeremy and Van Raamsdonk, Mark and Zibakhsh, Rana",
    title = "{Algebras for generalized entanglement wedges}",
    eprint = "2511.21852",
    archivePrefix = "arXiv",
    primaryClass = "hep-th",
    doi = "10.1007/JHEP07(2026)192",
    journal = "JHEP",
    volume = "07",
    pages = "192",
    year = "2026"
}

@article{DeBoer:2019kdj,
    author = "de Boer, Jan and Lamprou, Lampros",
    title = "{Holographic Order from Modular Chaos}",
    eprint = "1912.02810",
    archivePrefix = "arXiv",
    primaryClass = "hep-th",
    doi = "10.1007/JHEP06(2020)024",
    journal = "JHEP",
    volume = "06",
    pages = "024",
    year = "2020"
}

@article{Furuya:2023fei,
    author = "Furuya, Keiichiro and Lashkari, Nima and Moosa, Mudassir and Ouseph, Shoy",
    title = "{Information loss, mixing and emergent type III$_1$ factors}",
    eprint = "2305.16028",
    archivePrefix = "arXiv",
    primaryClass = "hep-th",
    year = "2023"
}

@article{Ouseph:2023juq,
    author        = "Ouseph, Shoy and Furuya, Keiichiro and Lashkari, Nima and Leung, Kwing Lam and Moosa, Mudassir",
    title         = "{Local Poincar\'e algebra from quantum chaos}",
    eprint        = "2310.13736",
    archivePrefix = "arXiv",
    primaryClass  = "hep-th",
    doi           = "10.1007/JHEP01(2024)112",
    journal       = "JHEP",
    volume        = "01",
    pages         = "112",
    year          = "2024"
}

@article{deBoer:2025rxx,
    author = "de Boer, Jan and Najian, Bahman and van der Heijden, Jeremy and Zukowski, Claire",
    title = "{Modular chaos, operator algebras, and the Berry phase}",
    eprint = "2505.04682",
    archivePrefix = "arXiv",
    primaryClass = "hep-th",
    doi = "10.1007/JHEP09(2025)086",
    journal = "JHEP",
    volume = "09",
    pages = "086",
    year = "2025"
}

@article{Klinger:2026kqj,
    author = "Klinger, Marc S.",
    title = "{How to have your wormholes and factorize, too}",
    eprint = "2602.15120",
    archivePrefix = "arXiv",
    primaryClass = "hep-th",
    month = "2",
    year = "2026"
}

@article{AliAhmad:2025oli,
    author = "Ali Ahmad, Shadi and Klinger, Marc S.",
    title = "{Extensions from within}",
    eprint = "2503.02944",
    archivePrefix = "arXiv",
    primaryClass = "hep-th",
    month = "3",
    year = "2025"
}

@article{AliAhmad:2024saq,
    author = "Ali Ahmad, Shadi and Klinger, Marc S.",
    title = "{Emergent geometry from quantum probability}",
    eprint = "2411.07288",
    archivePrefix = "arXiv",
    primaryClass = "hep-th",
    doi = "10.1103/PhysRevD.111.105015",
    journal = "Phys. Rev. D",
    volume = "111",
    number = "10",
    pages = "105015",
    year = "2025"
}

@article{Hollands:2020owv,
    author = "Hollands, Stefan",
    title = "{Variational approach to relative entropies with an application to QFT}",
    eprint = "2009.05024",
    archivePrefix = "arXiv",
    primaryClass = "quant-ph",
    doi = "10.1007/s11005-021-01474-2",
    journal = "Lett. Math. Phys.",
    volume = "111",
    number = "6",
    pages = "136",
    year = "2021"
}

@article{Sahu:2026xyt,
    author = "Sahu, Abhisek and van der Heijden, Jeremy and Van Raamsdonk, Mark and Zibakhsh, Rana",
    title = "{Algebraic structure in holographic tensor networks}",
    eprint = "2610.00478",
    archivePrefix = "arXiv",
    primaryClass = "hep-th",
    month = "9",
    year = "2026"
}

@article{jensen2023generalized,
    author = "Jensen, Kristan and Sorce, Jonathan and Speranza, Antony J.",
    title = "{Generalized entropy for general subregions in quantum gravity}",
    eprint = "2306.01837",
    archivePrefix = "arXiv",
    primaryClass = "hep-th",
    doi = "10.1007/JHEP12(2023)020",
    journal = "JHEP",
    volume = "12",
    pages = "020",
    year = "2023"
}

@article{faulkner2013quantum,
    author = "Faulkner, Thomas and Lewkowycz, Aitor and Maldacena, Juan",
    title = "{Quantum corrections to holographic entanglement entropy}",
    eprint = "1307.2892",
    archivePrefix = "arXiv",
    primaryClass = "hep-th",
    doi = "10.1007/JHEP11(2013)074",
    journal = "JHEP",
    volume = "11",
    pages = "074",
    year = "2013"
}

@article{lewkowycz2013generalised,
    author = "Lewkowycz, Aitor and Maldacena, Juan",
    title = "{Generalized gravitational entropy}",
    eprint = "1304.4926",
    archivePrefix = "arXiv",
    primaryClass = "hep-th",
    doi = "10.1007/JHEP08(2013)090",
    journal = "JHEP",
    volume = "08",
    pages = "090",
    year = "2013"
}

@article{dong2018entropy,
    author = "Dong, Xi and Lewkowycz, Aitor",
    title = "{Entropy, Extremality, Euclidean Variations, and the Equations of Motion}",
    eprint = "1705.08453",
    archivePrefix = "arXiv",
    primaryClass = "hep-th",
    doi = "10.1007/JHEP01(2018)081",
    journal = "JHEP",
    volume = "01",
    pages = "081",
    year = "2018"
}

@article{longo2022note,
    author = "Longo, Roberto and Witten, Edward",
    title = "{A note on continuous entropy}",
    eprint = "2202.03357",
    archivePrefix = "arXiv",
    primaryClass = "math-ph",
    doi = "10.4310/PAMQ.2023.v19.n5.a5",
    journal = "Pure Appl. Math. Quart.",
    volume = "19",
    number = "5",
    pages = "2501--2523",
    year = "2023"
}

@article{kudlerflam2023covariant,
    author = "Kudler-Flam, Jonah and Leutheusser, Samuel and Rahman, Adel A. and Satishchandran, Gautam and Speranza, Antony J.",
    title = "{Covariant regulator for entanglement entropy: Proofs of the Bekenstein bound and the quantum null energy condition}",
    eprint = "2312.07646",
    archivePrefix = "arXiv",
    primaryClass = "hep-th",
    doi = "10.1103/PhysRevD.111.105001",
    journal = "Phys. Rev. D",
    volume = "111",
    number = "10",
    pages = "105001",
    year = "2025"
}

@article{witten_2018,
    author = "Witten, Edward",
    title = "{APS Medal for Exceptional Achievement in Research: Invited article on entanglement properties of quantum field theory}",
    eprint = "1803.04993",
    archivePrefix = "arXiv",
    primaryClass = "hep-th",
    doi = "10.1103/RevModPhys.90.045003",
    journal = "Rev. Mod. Phys.",
    volume = "90",
    number = "4",
    pages = "045003",
    year = "2018"
}

@article{ASENS_1973_4_6_2_133_0,
     author = {Connes, Alain},
     title = {Une classification des facteurs de type ${\rm III}$},
     journal = {Annales scientifiques de l'\'Ecole Normale Sup\'erieure},
     pages = {133--252},
     publisher = {Elsevier},
     volume = {4e s{\'e}rie, 6},
     number = {2},
     year = {1973},
     doi = {10.24033/asens.1247},
     mrnumber = {49 #5865},
     zbl = {0274.46050},
     language = {fr},
     url = {http://www.numdam.org/articles/10.24033/asens.1247/}
}

@article{CONNES1980153,
title = {On the spatial theory of von Neumann algebras},
journal = {Journal of Functional Analysis},
volume = {35},
number = {2},
pages = {153-164},
year = {1980},
issn = {0022-1236},
doi = {https://doi.org/10.1016/0022-1236(80)90002-6},
url = {https://www.sciencedirect.com/science/article/pii/0022123680900026},
author = {A. Connes}
}

@book{kosaki1998type,
  title={Type III Factors and Index Theory},
  author={Kosaki, H.},
  series={Lecture Notes Series},
  url={https://books.google.nl/books?id=1W_vAAAAMAAJ},
  year={1998},
  publisher={Research Institute of Mathematics, Global Analysis Research Center, Seoul National University}
}

@article{longo1989index,
  title="{Index of subfactors and statistics of quantum fields. I}",
  author={Longo, Roberto},
  journal={Communications in mathematical physics},
  volume={126},
  number={2},
  pages={217--247},
  year={1989},
  publisher={Springer}
}

@inproceedings{pimsner1986entropy,
  title={Entropy and index for subfactors},
  author={Pimsner, Mihai and Popa, Sorin},
  booktitle={Annales scientifiques de l'Ecole normale sup{\'e}rieure},
  volume={19},
  pages={57--106},
  year={1986}
}

@misc{izumi2001canonicalextensionendomorphismstype,
      title="{Canonical extension of endomorphisms of type III factors}", 
      author={Masaki Izumi},
      year={2001},
      eprint={math/0104228},
      archivePrefix={arXiv},
      primaryClass={math.OA},
      url={https://arxiv.org/abs/math/0104228}, 
}

@article{vanderHeijden:2024tdk,
    author = "van der Heijden, Jeremy and Verlinde, Erik",
    title = "{An operator algebraic approach to black hole information}",
    eprint = "2408.00071",
    archivePrefix = "arXiv",
    primaryClass = "hep-th",
    doi = "10.1007/JHEP02(2025)207",
    journal = "JHEP",
    volume = "02",
    pages = "207",
    year = "2025"
}

@article{Nill:1994be,
    author = "Nill, Florian and Wiesbrock, Hans-Werner",
    title = "{A Comment on Jones inclusions with infinite index}",
    eprint = "hep-th/9411084",
    archivePrefix = "arXiv",
    reportNumber = "SFB-288-144",
    doi = "10.1142/S0129055X95000244",
    journal = "Rev. Math. Phys.",
    volume = "7",
    pages = "599--630",
    year = "1995"
}

@article{HAAGERUP1979175,
title = "{Operator valued weights in von Neumann algebras, I}",
journal = {Journal of Functional Analysis},
volume = {32},
number = {2},
pages = {175-206},
year = {1979},
issn = {0022-1236},
doi = {https://doi.org/10.1016/0022-1236(79)90053-3},
url = {https://www.sciencedirect.com/science/article/pii/0022123679900533},
author = {Uffe Haagerup}
}

@article{witten2022gravity,
    author = "Witten, Edward",
    title = "{Gravity and the crossed product}",
    eprint = "2112.12828",
    archivePrefix = "arXiv",
    primaryClass = "hep-th",
    doi = "10.1007/JHEP10(2022)008",
    journal = "JHEP",
    volume = "10",
    pages = "008",
    year = "2022"
}

@article{Leutheusser:2021qhd,
    author = "Leutheusser, Samuel and Liu, Hong",
    title = "{Causal connectability between quantum systems and the black hole interior in holographic duality}",
    eprint = "2110.05497",
    archivePrefix = "arXiv",
    primaryClass = "hep-th",
    reportNumber = "MIT-CTP/5335",
    doi = "10.1103/PhysRevD.108.086019",
    journal = "Phys. Rev. D",
    volume = "108",
    number = "8",
    pages = "086019",
    year = "2023"
}

@article{leutheusser2021emergent,
    author = "Leutheusser, Samuel and Liu, Hong",
    title = "{Emergent Times in Holographic Duality}",
    eprint = "2112.12156",
    archivePrefix = "arXiv",
    primaryClass = "hep-th",
    reportNumber = "MIT-CTP/5382",
    doi = "10.1103/PhysRevD.108.086020",
    journal = "Phys. Rev. D",
    volume = "108",
    number = "8",
    pages = "086020",
    year = "2023"
}

@article{wiesbrock1993halfsided,
    author = "Wiesbrock, H. W.",
    title = "{Half sided modular inclusions of von Neumann algebras}",
    reportNumber = "SFB-288-17",
    doi = "10.1007/BF02098019",
    journal = "Commun. Math. Phys.",
    volume = "157",
    pages = "83--92",
    year = "1993",
    note = "[Erratum: Commun.Math.Phys. 184, 683--685 (1997)]"
}

@article{jones1983index,
  title={Index for subfactors},
  author={Jones, Vaughan FR},
  journal={Inventiones mathematicae},
  volume={72},
  number={1},
  pages={1--25},
  year={1983},
  publisher={Springer}
}

@article{leutheusser2022subalgebra,
    author = "Leutheusser, Sam and Liu, Hong",
    title = "{Subregion-subalgebra duality: Emergence of space and time in holography}",
    eprint = "2212.13266",
    archivePrefix = "arXiv",
    primaryClass = "hep-th",
    doi = "10.1103/PhysRevD.111.066021",
    journal = "Phys. Rev. D",
    volume = "111",
    number = "6",
    pages = "066021",
    year = "2025"
}

@article{Almheiri2019entropy,
    author = "Almheiri, Ahmed and Mahajan, Raghu and Maldacena, Juan and Zhao, Ying",
    title = "{The Page curve of Hawking radiation from semiclassical geometry}",
    eprint = "1908.10996",
    archivePrefix = "arXiv",
    primaryClass = "hep-th",
    doi = "10.1007/JHEP03(2020)149",
    journal = "JHEP",
    volume = "03",
    pages = "149",
    year = "2020"
}

@article{Sahu:2026rwk,
    author = "Sahu, Abhisek and van der Heijden, Jeremy and Van Raamsdonk, Mark and Zibakhsh, Rana",
    title = "{Factor Code Networks}",
    eprint = "2610.00469",
    archivePrefix = "arXiv",
    primaryClass = "quant-ph",
    month = "9",
    year = "2026"
}

@article{Longo1987,
  author  = {Longo, Roberto},
  title   = {Simple injective subfactors},
  journal = {Advances in Mathematics},
  volume  = {63},
  number  = {2},
  pages   = {152--171},
  year    = {1987},
  doi     = {10.1016/0001-8708(87)90051-X}
}

@article{dong2016deriving,
    author = "Dong, Xi and Lewkowycz, Aitor and Rangamani, Mukund",
    title = "{Deriving covariant holographic entanglement}",
    eprint = "1607.07506",
    archivePrefix = "arXiv",
    primaryClass = "hep-th",
    doi = "10.1007/JHEP11(2016)028",
    journal = "JHEP",
    volume = "11",
    pages = "028",
    year = "2016"
}

@book{ohya2004quantum,
  title={Quantum entropy and its use},
  author={Ohya, Masanori and Petz, D{\'e}nes},
  year={2004},
  publisher={Springer Science \& Business Media}
}

@article{penington2020entanglement,
    author = "Penington, Geoffrey",
    title = "{Entanglement Wedge Reconstruction and the Information Paradox}",
    eprint = "1905.08255",
    archivePrefix = "arXiv",
    primaryClass = "hep-th",
    doi = "10.1007/JHEP09(2020)002",
    journal = "JHEP",
    volume = "09",
    pages = "002",
    year = "2020"
}

@book{takesaki2003theory2,
  author    = {Takesaki, Masamichi},
  title     = {Theory of Operator Algebras {II}},
  series    = {Encyclopaedia of Mathematical Sciences},
  volume    = {125},
  year      = {2003},
  publisher = {Springer},
  address   = {Berlin, Heidelberg},
  isbn      = {978-3-540-42914-2},
  doi       = {10.1007/978-3-662-10451-4}
}

@article{Chandrasekaran:2022eqq,
    author = "Chandrasekaran, Venkatesa and Penington, Geoff and Witten, Edward",
    title = "{Large N algebras and generalized entropy}",
    eprint = "2209.10454",
    archivePrefix = "arXiv",
    primaryClass = "hep-th",
    doi = "10.1007/JHEP04(2023)009",
    journal = "JHEP",
    volume = "04",
    pages = "009",
    year = "2023"
}

@article{Chandrasekaran:2022cip,
    author = "Chandrasekaran, Venkatesa and Longo, Roberto and Penington, Geoff and Witten, Edward",
    title = "{An algebra of observables for de Sitter space}",
    eprint = "2206.10780",
    archivePrefix = "arXiv",
    primaryClass = "hep-th",
    doi = "10.1007/JHEP02(2023)082",
    journal = "JHEP",
    volume = "02",
    pages = "082",
    year = "2023"
}

@article{Faulkner:2024gst,
    author = "Faulkner, Thomas and Speranza, Antony J.",
    title = "{Gravitational algebras and the generalized second law}",
    eprint = "2405.00847",
    archivePrefix = "arXiv",
    primaryClass = "hep-th",
    doi = "10.1007/JHEP11(2024)099",
    journal = "JHEP",
    volume = "11",
    pages = "099",
    year = "2024"
}

@article{araki1977relative,
  title={Relative entropy for states of von Neumann algebras II},
  author={Araki, Huzihiro},
  journal={Publications of the Research Institute for Mathematical Sciences},
  volume={13},
  number={1},
  pages={173--192},
  year={1977},
  publisher={Research Institute forMathematical Sciences}
}

@article{Klinger:2026tws,
    author = "Klinger, Marc S. and Kudler-Flam, Jonah and Satishchandran, Gautam",
    title = "{Generalized black hole entropy is von Neumann entropy. II. The complete symmetry group and edge modes}",
    eprint = "2601.07910",
    archivePrefix = "arXiv",
    primaryClass = "hep-th",
    doi = "10.1103/tb6y-lsfv",
    journal = "Phys. Rev. D",
    volume = "114",
    number = "6",
    pages = "065010",
    year = "2026"
}

@article{AliAhmad:2023etg,
    author = "Ali Ahmad, Shadi and Jefferson, Ro",
    title = "{Crossed product algebras and generalized entropy for subregions}",
    eprint = "2306.07323",
    archivePrefix = "arXiv",
    primaryClass = "hep-th",
    doi = "10.21468/SciPostPhysCore.7.2.020",
    journal = "SciPost Phys. Core",
    volume = "7",
    pages = "020",
    year = "2024"
}

@article{Palumbo:2026eyg,
    author = "Palumbo, Paolo",
    title = "{A QFT information protocol for charged black holes}",
    eprint = "2602.10733",
    archivePrefix = "arXiv",
    primaryClass = "hep-th",
    doi = "10.1007/JHEP10(2026)259",
    journal = "JHEP",
    volume = "10",
    pages = "259",
    year = "2026"
}

@article{Page:1993wv,
    author = "Page, Don N.",
    title = "{Information in black hole radiation}",
    eprint = "hep-th/9306083",
    archivePrefix = "arXiv",
    reportNumber = "ALBERTA-THY-24-93",
    doi = "10.1103/PhysRevLett.71.3743",
    journal = "Phys. Rev. Lett.",
    volume = "71",
    pages = "3743--3746",
    year = "1993"
}

@article{Page:1993df,
    author = "Page, Don N.",
    title = "{Average entropy of a subsystem}",
    eprint = "gr-qc/9305007",
    archivePrefix = "arXiv",
    reportNumber = "ALBERTA-THY-22-93",
    doi = "10.1103/PhysRevLett.71.1291",
    journal = "Phys. Rev. Lett.",
    volume = "71",
    pages = "1291--1294",
    year = "1993"
}

@article{takesaki1972conditional,
  title={Conditional expectations in von Neumann algebras},
  author={Takesaki, Masamichi},
  journal={Journal of Functional Analysis},
  volume={9},
  number={3},
  pages={306--321},
  year={1972},
  publisher={Elsevier}
}

\end{document}